\documentclass{aa}
\usepackage[normalem]{ulem}
\usepackage{placeins}
\usepackage[table,usenames,dvipsnames]{xcolor} 
\usepackage{calc}
\usepackage{amsmath,amssymb,graphicx}
\usepackage{tensor}
\usepackage{bm}
\usepackage{times}
\usepackage{tabularx}
\usepackage[varg]{txfonts}
\usepackage{float}
\usepackage{dcolumn}
\usepackage[nolist,nohyperlinks]{acronym}
\usepackage{xspace}
\usepackage[abs]{overpic}
\usepackage{pict2e}
\usepackage{enumitem}
\usepackage[utf8]{inputenc}
\usepackage{gensymb}
\usepackage{caption}
\usepackage{booktabs,multirow}
\usepackage{longtable}
\usepackage{verbatim}
\usepackage{csquotes}
\usepackage[export]{adjustbox}
\definecolor{monorange}{HTML}{5F8FD8}
\definecolor{monbleu}{HTML}{F4A259}
\usepackage{subfigure}
\usepackage[pdfborder={0 0 0},colorlinks=true,citecolor=NavyBlue]{hyperref}
\usepackage{linenoaa}
\usepackage{soul}
\usepackage{dblfloatfix}
\usepackage{cleveref}
\usepackage{hhline}

\begin{document}

\title{Binary neutron star formation channels: connecting stellar evolution to gravitational-wave observations}
\titlerunning{BNS formation channels}

\author{Mathieu Venet \inst{1} \and Irina Dvorkin \inst{1,2}}
\authorrunning{M. Venet \& I. Dvorkin}

\author{Mathieu Venet \inst{1} \and Irina Dvorkin \inst{1,2}}

\institute{
  Institut d’Astrophysique de Paris, UMR 7095, CNRS and Sorbonne Université, 98 bis boulevard Arago, 75014 Paris, France 
\and
Institut Universitaire de France, Minist\`ere de l’Enseignement Sup\'erieur et de la Recherche, 1 rue Descartes, 75231 Paris Cedex F-05, France
  }

\abstract
{Radio pulsar surveys and gravitational-wave observations have revealed a population of binary neutron stars (BNSs) that is expected to grow substantially in the coming years. However, determining the nature of their stellar progenitors remains challenging given the uncertainties in binary evolution modelling.}
{We investigate how the formation channels of BNS depend on the uncertain binary-evolution parameters, and how these channels and their characteristics impact direct observables such as the cosmological merger rate.}
{We use a newly developed formation-channel extraction method, based on the key phases of binary evolution, to analyse a BNS population grid of 72 \textsc{COSMIC} models, each simulated in 20 metallicity bins. We group the resulting evolution paths into main formation channels and study their parameter spaces, their formation efficiency and  contribution to the cosmological merger rate.}
{We find that six formation channels describe on average $97.4\,\%$ of all BNS ($98.6\,\%$ of merging BNS) across all of our models. They fall into two families, distinguished by the progenitor mass: low-mass progenitors avoid binary disruption through envelope mass loss, which leads to electron-capture supernovae or weaker kicks, whereas high-mass progenitors rely on common-envelope evolution. The relative importance of the channels depends strongly on the common-envelope efficiency and on the natal-kick prescription, and varies with metallicity because of features of single-star evolution. However within each family, different channels give rise to BNS with indistinguishable properties.  The cosmological merger rate is dominated by high-mass channels in most models, and among the models compatible with  GWTC-5.0, two channels account, on average, for \(86\)--\(89\,\%\) of the local rate.}
{We have identified two formation channel families and characterized their properties. The relative contributions of individual channels to the total BNS merger rate exhibit degeneracies with both the binary evolution parameters and the adopted redshift–metallicity relation. Our findings underscore the need to better constrain both binary evolution physics and the cosmic chemical enrichment history to unravel the stellar origins of BNS.}

\maketitle

\section{Introduction} \label{Introduction}

Binary neutron stars (BNS) are  associated to a wide range of multi-messenger signals: double neutron stars  (DNS; pulsar with a neutron star companion) observed in radio \citep{2005yCat.7245....0M}, BNS mergers detected in gravitational waves \citep{2017ApJ...848L..12A,2017PhRvL.119p1101A,2020ApJ...892L...3A}, kilonovae \citep{Metzger_2019} and short gamma-ray bursts \citep{2014ARA&A..52...43B,2015JHEAp...7...73D}. Direct observations of BNS remain scarce, however. About 20 DNS are confirmed in radio \citep{Farrow_2019}, and only two BNS mergers are confirmed in gravitationnal waves as of the GWTC-5.0 data release by the LIGO-Virgo-Kagra Collaboration \citep{theligoscientificcollaboration2026gwtc50populationpropertiesmerging,2020ApJ...892L...3A}. Other observables, such as short gamma-ray bursts, are much more numerous but harder to link directly to BNS properties \citep{Bromberg_2013,Sarin_2022}.

Even with such limited data, the observations already hint that BNS form through several distinct channels. The two GW-detected BNS have very different chirp masses, and the mass distribution of Galactic DNS differs markedly from that of extragalactic mergers \citep{2020ApJ...892L...3A}. Since these observables probe different merger delay times and different populations (Galactic versus extragalactic), this difference could reflect different evolutionary paths, which impact both the delay times and the NS masses at formation \citep{Kruckow2020,Galaudage_2021}. Modelling BNS formation channels is therefore essential to interpret observations, as well as to establish the connections between BNS populations and other phenomena, such as X-ray binaries, accretion-induced collapse events, recycled pulsars, and supernovae \citep{Belczynski_2010,10.1093/mnras/stv990,Zhu_2015,2017ApJ...846..170T,Chruslinska_2017,Richardson_2023}.

However, BNS formation involves several complex and uncertain phases of binary and single-star evolution, such as Roche-lobe overflow \citep[RLOF][]{1997A&A...327..620S,2015ApJ...812...40G}, which can be stable or unstable, the latter leading to common-envelope (CE) phases \citep{2002MNRAS.329..897H,2013A&ARv..21...59I}, supernova (SN) kicks that can disrupt the binary \citep{2005MNRAS.360..974H} and stellar winds. In particular, the outcome of mass-transfer episodes, and whether they proceed stably or lead to a CE phase, strongly affects the subsequent orbital evolution and the fate of the binary \citep{2002MNRAS.329..897H,2011MNRAS.411.2277D,Ricker_2018}. While CE evolution can significantly shrink the orbital separation, allowing systems to merge within a Hubble time, stable mass transfer can strip stellar envelopes and modify core growth, potentially leading to electron-capture supernovae (ECSNe), which are generally associated with relatively low natal kicks \citep{Podsiadlowski_2004,Wang_2026}. The magnitude of natal kicks is itself a major uncertainty, as it determines the probability of binary disruption following each supernova and strongly influences the orbital properties of surviving systems \citep{2016MNRAS.456.4089B,2020ApJ...891..141G,Chu_2021,Vigna_G_mez_2025,Disberg_2025}.  All of these processes are implemented in population-synthesis codes \citep{2002MNRAS.329..897H,2008ApJS..174..223B,2018MNRAS.474.2959G,2018MNRAS.481.1908K,2018MNRAS.479...75S,2018MNRAS.480.2011G,Breivik_2020,2019MNRAS.485..889S,2023MNRAS.524..426I,Fragos_2023,2025ApJS..280...43T,andrews2025posydonversion2population}, which follow the evolution of binaries starting from the main sequence to obtain a statistically relevant population of compact objects. They rely on different prescriptions, particularly for single-star evolution, which forms the backbone of these codes \citep{2000MNRAS.315..543H,Paxton2011MESA,Bressan2012PARSEC}. In addition, the relative importance of the different processes is expected to depend on the metallicity of the progenitors, and thus on the redshift and evolutionary stage of the host galaxy. As a result, population-synthesis codes predict BNS formation channels that differ greatly in both their dominance and their main evolutionary mechanisms \citep{2018MNRAS.481.4009V,Andrews_2015,Pellouin_2025,venet2026binaryneutronstarpopulations}. The same difficulty affects binary black hole (BBH) mergers, for which far more observations are available but whose stellar-origin formation channels are still highly debated for the same reasons \citep{Zevin_2021,Stevenson_2022,broekgaarden2026lowerratesclaimsbinary}.

Even if these uncertainties were resolved, formation channels remain difficult to compare between studies as their very definition is not unique. Building channels requires characterising the evolution of potentially thousands of systems, identifying the key physical processes, and regrouping the paths according to their evolutionary behaviour and the properties of the resulting BNS. Since population-synthesis outputs and prescriptions differ, the same population can be presented through different prisms as some studies define channels using initial conditions \citep{Pellouin_2025}, others using key evolutionary events \citep{Iorio_2023}, or the observable properties and parameter space of the resulting compact objects \citep{Stevenson_2015}. Obtaining channels that can be easily compared across models and codes is therefore a challenge in itself.

Inferring channels from the current BNS sample remains difficult \citep{Farrow_2019,Dhurkunde_2025}, but the number of detections will soon increase dramatically. The Square Kilometre Array \citep[SKA;][]{lazio2009squarekilometrearray} is expected to detect several hundred Galactic DNS \citep[see][]{2018RSPTA.37670293S,2023MNRAS.526.2210S}, and the LIGO-Virgo-KAGRA network \citep[LVK;][]{2015CQGra..32g4001L,2015CQGra..32b4001A,2021PTEP.2021eA101A} may detect many more BNS mergers once it reaches its design sensitivity. LISA \citep{AmaroSeoane2017}, although not optimally suited to BNS mergers, could detect a limited number of Galactic BNS in their inspiral phase \citep{Lau_2020,2022ApJ...937..118W}, probing a population further from merger. Third-generation GW detectors, the Einstein Telescope \citep{2010CQGra..27s4002P,2011CQGra..28i4013H} and Cosmic Explorer \citep{2019BAAS...51g..35R,2021arXiv210909882E}, are expected to detect up to $10^5$ BNS mergers per year \citep{2023JCAP...07..068B,Abac_2026}, offering statistically relevant BNS populations and their related parameter spaces \citep{2026A&A...711A.211T}. Other missions could also help to constrain the uncertainties of population-synthesis models. Gaia \citep{Prusti2016}, for example, through its astrometric samples of binaries with compact or evolved companions could be used to probe stable mass transfer (MT) in compact systems \citep{shahaf2024triagegaiadr3astrometric} and the strength of SN kicks of systems in wide orbits \citep{Igoshev_2019}. Importantly, each observational technique is sensitive to a different region of the BNS parameter space, and  therefore potentially different formation channels.

In this study we use the BNS population grid described in \citet{venet2026binaryneutronstarpopulations} and introduce a new method to infer formation channels and their observable characteristics, based on the definition of key evolutionary phases of BNS formation. We apply it to all 72 models and 20 metallicity bins of the grid, in order to identify channels that are common to every explored combination of population-synthesis parameters, and thus robust at least with respect to our models.

The paper is structured as follows. We  describe the simulation set-up, our method to extract formation channels and compute cosmological merger rates in Section~\ref{sec:methodology}.
In Section~\ref{Formation channels characterization}, we characterise in detail the channels we find and we discuss their relative importance and contribution to formation efficiency in Section~\ref{Formation efficiency}. In Section~\ref{merger rates analysis} we examine their impact on the cosmological merger rate and we conclude in Sect.~\ref{section:discussion}.

\section{BNS Population sample and methods}
\label{sec:methodology}

\subsection{Simulations set-up}\label{section:COSMIC}

In this work, we use the BNS population presented in \citet{venet2026binaryneutronstarpopulations}.  The populations were simulated using the publicly available code \textbf{COSMIC}\footnote{\url{https://github.com/COSMIC-PopSynth/COSMIC}}~\citep[Compact Object Synthesis and Monte Carlo Investigation Code;][]{Breivik_2020}, a rapid binary population-synthesis framework specifically designed to study the formation and evolution of compact-object binaries. We adopt a slightly modified version of \textit{COSMIC} v3.6, described in detail in \citet{venet2026binaryneutronstarpopulations}.

The population grid explores four key parameters expected to influence BNS formation, across $20$ metallicity bins. These parameters are as follows. \textbf{QCFLAG} selects the prescription used to determine the critical mass ratio, $q = M_{\rm donor}/M_{\rm accretor}$, for the onset of unstable mass transfer and CE evolution during RLOF. \textbf{ALPHA} sets the efficiency of CE evolution. \textbf{KICKFLAG} determines the adopted natal kick prescription, while \textbf{CE\_kickflag} specifies the treatment of a supernova occurring during a CE phase. The metallicity grid spans values from $Z = 10^{-4}$ to $Z = Z_\odot$, covering environments ranging from present-day star formation to Population~II stellar populations \citep{2025A&A...704A..54M,2004ApJ...616L..87F}. For the stellar populations considered here, we adopt the initial mass function (IMF) of \citet{2003PASP..115..763C} to generate the initial binary population. We draw the initial orbital separations and eccentricities from the distributions described in \citet{2012Sci...337..444S}. A more complete description of the explored parameters is provided in Appendix~\ref{cosmic parameters}.

\subsection{Formation channel analysis method} \label{analysis method}

The goal of this work is to study the formation channels of our BNS populations. To this end, we define several key moments in the life of the binary, either related to single-star evolution, or specific binary interactions, and then identify evolution paths based on these key moments. This approach allows to process our entire catalogue of models with varying and flexible binary evolution parameters and across different metallicities.

As discussed in Sect.~\ref{Introduction}, we consider that a small number of key evolution phases is sufficient to describe how a binary born on the main sequence can become a system as rare as a BNS. Specifically, we define $10$ flags, such that each flag takes a number associated with the characteristic we want to highlight, or the number $0$ if the corresponding phase does not occur for the system. This is the flexible part of the method: the tested characteristics can be changed, or entire new flags added, with little effort. The complete list of flags and of their characteristics is given in Table~\ref{tab:evolution_steps}. They can be divided into three categories.

The first category is the binary interactions and their timing relative to the formation of both compact objects. It includes stable mass transfer (noted MT) and common envelope phases (noted CE), which are believed to be the main binary interactions driving compact object formation \citep{Ivanova_2013,Tauris_2017}. The first characteristic of each interaction is its timing: it is labelled A if it occurs before the formation of the first neutron star (e.g. MT\_A) and B if it occurs between the formation of the first and second neutron stars (e.g. MT\_B). This distinction is essential, because the conditions for mass-transfer stability, the course of a CE and the possible accretion of stellar winds are drastically different once one of the stars is a compact object \citep{2018MNRAS.481.4009V,Ivanova_2013}. The other characteristics depend on the interaction. For MT, we record whether donor and accretor are of similar stellar types, and whether the MT occurs before a CE. The former describes how synchronised the evolution of the two stars must be for the MT to take place, and the latter whether the MT can influence a subsequent phase of unstable mass transfer before the formation of the first compact object. For CE, we record whether the phase is single or double, and whether it is triggered by the mass ratio of the two stars or by a contact between their envelopes. The former describes the survival conditions in terms of orbital energy and the state of the stars after the CE. The latter distinguishes CE triggered by direct contact, where only the separation is relevant, from CE triggered by the mass ratio $q$ alone (in that case this is highly relevant for specific stellar types and \textit{QCFLAG} prescriptions).

The second category is related to single-star evolution, such as whether a star goes through specific stellar types and which type of SN each star undergoes.

The third category combines several conditions and is specific to the way \textit{COSMIC} and other codes treat SNe occurring during a binary interaction, namely as the SN and the interaction happening in the same time step. We define whether an SN occurs during a stable mass transfer (MT\_synch) or during a CE (CE\_synch). MT\_synch matters because it corresponds to mass transfer onto a compact object, which connects these phases to potential observable signatures such as HMXBs. CE\_synch matters because of the way the SN kick and the remnant masses are treated. For the latter, the physical meaning of the flag depends strongly on the \textit{CE\_KICKFLAG} prescription (see Sect.~\ref{section:COSMIC}): the masses and separation used for the kick, the remnant masses and the separation calculation during the CE are drawn as if the system had not gone through the CE for \textit{CE\_KICKFLAG} = 1, or as if it had just survived it for \textit{CE\_KICKFLAG} = 2.

Finally, a merger feature is added to explore how the evolution paths of rapidly merging and non-merging systems differ.

Using these flags, each BNS system evolved in our simulations is categorized by a string of numbers encoding the flags of each of the 10 evolutionary steps. This representation retains enough information to describe the main evolutionary history of the system and to identify the key processes that drive its properties and their evolution with parameters such as metallicity, while deliberately leaving out irrelevant or subdominant processes. By expressing binary evolution as a sequence of discrete, physically motivated steps, we aim to highlight genuine correlations between key events in the life of a binary. This naturally allows the identification and classification of formation channels from the evolutionary history rather than from the initial conditions. A schematic representation of how the method operates is shown in Fig.~\ref{fig:method_cartoon} in the Appendix.

This method allows us to explore the strong correlations between the different evolution phases leading to BNS formation. Technically, our method produces more than one million evolution paths. However, BNS formation is subject to strong constraints: the system must survive two kicks that could disrupt it, avoid an early merger due to unstable mass transfer, and end with core masses within the narrow NS mass range. Most flag combinations are therefore inefficient at producing BNS, either because they do not satisfy the NS mass constraints or because they lead to excessive orbital shrinkage. As a result, only around a hundred evolution paths can actually lead to a BNS, and only about a dozen produce BNS efficiently in a given population with fixed parameters. A direct example of such simulation outputs is shown in Fig.~\ref{fig:method_cartoon} in the Appendix.

Moreover, when the paths are grouped by main parameters or metallicity, they behave very similarly across the different models. This allows us to regroup the reduced set of paths, across metallicities and model parameters, into global formation channels that are supposed to be universal in our population grids. These channels remain detailed enough to give the conditions, the final observable characteristics and the key evolutionary events of each formation channel, while preserving a physically meaningful description of the binary evolution.

The difficulty of the method lies in balancing information content and tractability. With too many flags or too many characteristics per flag, the number of evolution paths per BNS population becomes very large and burdened with non-essential features, which makes them hard to analyse and to regroup into relevant common channels. With too little information, we lose the insight needed to understand the potentially complex dependence of the evolution on metallicity and on the explored model parameters.

\begin{table*}
\centering
\caption{Definition of the evolutionary steps and associated flags used to encode binary evolutionary paths.}
\label{tab:evolution_steps}
\renewcommand{\arraystretch}{1.35}
\setlength{\tabcolsep}{3pt}

\begin{tabularx}{\textwidth}{@{}p{1.35cm} X | p{1.65cm} X@{}}
\hline\hline
Event & Characteristics & Event & Characteristics \\
\hline\hline

MT\_A &
0: no stable MT before SN$_1$ \vspace{1mm}\newline
1: stable MT with $kstar_1 \neq kstar_2$ before CE$_1$ \vspace{1mm}\newline
2: stable MT with $kstar_1 = kstar_2$ before CE$_1$ \vspace{1mm}\newline
3: stable MT with $kstar_1 \neq kstar_2$ after CE$_1$ \vspace{1mm}\newline
4: stable MT with $kstar_1 = kstar_2$ after CE$_1$ \vspace{1mm}\newline
5: stable MT without CE before SN$_1$, $kstar_1 \neq kstar_2$, and $kstar = 6$ \vspace{1mm}\newline
6: stable MT without CE before SN$_1$, $kstar_1 \neq kstar_2$, and $kstar \neq 6$ \vspace{1mm}\newline
7: stable MT without CE before SN$_1$, $kstar_1 = kstar_2$
&
SN\_type$_{1,2}$ &
1: CCSN \vspace{1mm}\newline
2: ECSN \vspace{1mm}\newline
3: USSN \vspace{1mm}\newline
4.1: AIC during stable RLOF ($kstar=15$ during RLOF) \vspace{1mm}\newline
4.2: AIC through stellar winds ($kstar=15$ outside stable RLOF)
\\
\hline

CE\_A &
0: no CE before SN$_1$ \vspace{1mm}\newline
1: single CE before SN$_1$ triggered by contact \vspace{1mm}\newline
2: single CE before SN$_1$ without contact \vspace{1mm}\newline
3: double CE before SN$_1$ triggered by contact \vspace{1mm}\newline
4: double CE before SN$_1$ without contact
&
CE\_synch &
0: no SN occurring during a CE \vspace{1mm}\newline
1: only SN$_1$ occurs inside a CE \vspace{1mm}\newline
2: only SN$_2$ occurs inside a CE \vspace{1mm}\newline
3: SN$_1$ occurs inside a CE and SN$_2$ inside a different CE \vspace{1mm}\newline
4: SN$_1$ and SN$_2$ occur inside the same CE
\\
\hline

MT\_B &
0: no stable MT between SN$_1$ and SN$_2$ \vspace{1mm}\newline
1: stable MT between SN$_1$ and SN$_2$ without CE$_2$ \vspace{1mm}\newline
2: stable MT before CE$_2$ (if a CE occurs between SN$_1$ and SN$_2$) \vspace{1mm}\newline
3: stable MT after CE$_2$
&
MT\_synch &
0: no SN occurring during stable MT \vspace{1mm}\newline
1: only SN$_1$ occurs during stable MT \vspace{1mm}\newline
2: only SN$_2$ occurs during stable MT \vspace{1mm}\newline
3: SN$_1$ and SN$_2$ occur during two different stable MT phases \vspace{1mm}\newline
4: Both SNe occur during the same stable MT phase
\\
\hline

CE\_B &
0: no CE between SN$_1$ and SN$_2$ \vspace{1mm}\newline
1: CE between SN$_1$ and SN$_2$ triggered by contact  \vspace{1mm}\newline
2: CE between SN$_1$ and SN$_2$ without contact
&
Merger &
0: no merger before a Hubble time  \vspace{1mm}\newline
1: merger before a Hubble time 
\\
\hline\hline

\end{tabularx}
\end{table*}

\subsection{Cosmological merger-rate calculations}
\label{sec:merger-rates}

Following the approach adopted in our previous work \citep{venet2026binaryneutronstarpopulations}, we compute the cosmological BNS merger-rate density using \textit{cosmoRate} \citep{2020ApJ...898..152S,2021MNRAS.502.4877S}, a numerical framework that combines the cosmic star formation history with the metallicity-dependent merger efficiencies and delay-time distributions obtained from population-synthesis simulations. For each of our \textit{COSMIC} populations, we compute the formation efficiency,

\vspace{-0.2cm}
\begin{equation}
\eta(Z) = \frac{\mathcal{N}_{\mathrm{TOT}}(Z)}{M_{\star}(Z)},
\label{eq:formation efficiency}
\end{equation}

\vspace{-0.1cm}

\noindent
and the merger efficiency,
\vspace{-0.23cm}

\begin{equation}
\eta_{\rm merge}(Z) =
\frac{\mathcal{N}_{\rm merge}(Z)}{M_{\star}(Z)},
\label{eq:Merger efficiency}
\end{equation}

where $\mathcal{N}_{\mathrm{TOT}}(Z)$ is the total number of BNS systems formed at metallicity $Z$, $\mathcal{N}_{\rm merge}(Z)$ is the number of systems merging within a Hubble time, and $M_{\star}(Z)$ is the total stellar mass formed in the simulated population, including single and binary stars. Both efficiencies are derived directly from our \textit{COSMIC} simulations and are provided to \textit{cosmoRate} together with the corresponding delay-time distributions.

The cosmic star formation rate is adopted from \citet{2017ApJ...840...39M}, while we explore three prescriptions for the redshift evolution of the mean metallicity: the \textit{linear} model \citep{2008MNRAS.383.1439G,2018A&A...611A..76D}, the \textit{MandF2017} model \citep{2017ApJ...840...39M}, and the analytical prescription of \citet{2016Natur.534..512B}.

The resulting merger-rate density therefore depends on both the assumed metallicity evolution and the binary-evolution prescriptions explored in our simulations. The formalism, adopted parameters, and detailed definitions of the quantities entering the calculation are provided in Appendix~\ref{app:merger-rate}.
\section{Formation channels characterization} \label{Formation channels characterization}

Using the method described in Section~\ref{analysis method}, we analysed the formation pathways of our BNS populations and identified six main formation channels that recur across all 72 models and 20 metallicity bins. Our aim was to determine whether this relatively small set of channels could provide an adequate description across all the populations considered. In the following we define the coverage \[
\mathrm{cov} = \frac{N_{\mathrm{described}}}{N_{\mathrm{total}}},
\] where \(N_{\mathrm{described}}\) is the number of BNS systems described by our formation channels, and \(N_{\mathrm{total}}\) is the total number of BNS systems. This quantity allows us to asses the relevance of our formation channels analysis. 

Considering the entire BNS population, including all systems irrespective of whether they merge within a Hubble time, we obtain a mean coverage of \boldsymbol{$97.42\,\%$} across all model-metallicity combinations. The coverage ranges from a minimum of \boldsymbol{$79.87\,\%$}, reached in a single model at a single metallicity, to a maximum of \boldsymbol{$100\,\%$}, with a standard deviation of \boldsymbol{$2.43 \%$}. Furthermore, \boldsymbol{$98\,\%$} of the individual populations have a coverage exceeding \boldsymbol{$95\,\%$}. We also computed the coverage restricted to the merging population, $cov_{merge}$, defined as systems that merge within a Hubble time. In this case, the mean coverage increases to \boldsymbol{$98.60\,\%$}, with a minimum of \boldsymbol{$68.90\,\%$}, a maximum of \boldsymbol{$100\,\%$}, and a standard deviation of \boldsymbol{$2. \%$}. These results show that the six identified channels provide a comprehensive description of our populations, both for the general population and for the systems that contribute to the BNS merger population.

\subsection{Broad Formation-Channel Categories} \label{broad formation channels categories}

The six formation channels can be grouped into two broad families, primarily distinguished by the initial mass of the primary progenitor. Since the minimum and maximum initial masses required to form a NS depend on metallicity, the boundary between these two families is not defined by a single fixed mass threshold. Nevertheless, the low-mass progenitors typically occupy an initial primary-mass range of approximately $6.5$--$9\,M_\odot$, while the high-mass progenitors lie in the range of approximately $10$--$30\,M_\odot$. A more physically motivated distinction can be made by considering the late evolutionary phases experienced by the progenitor stars. In our classification, low-mass progenitors are characterised by the occurrence of at least one of two phases: the Thermally Pulsating Asymptotic Giant Branch (TAGB) or, when the star has been stripped of its envelope, the Naked Helium Star Giant Branch (NHeGB). Conversely, high-mass progenitor channels are characterised by the absence of both phases. We use the occurrence or absence of these phases as a criterion to distinguish the two families, rather than imposing a fixed initial-mass threshold. This approach accounts for the dependence of these evolutionary phases on single-star evolution, and hence on both stellar mass and metallicity.

The occurrence of the TAGB and NHeGB phases helps explain the differences between the evolutionary pathways of the two progenitor families. Both phases are associated with substantial envelope mass loss during the late stages of stellar evolution. For low-mass progenitors, this mass loss can bring the collapsing core into the mass range for ECSN. Alternatively, in models using \textit{KICKFLAG = 2}, it can reduce the ejecta mass entering the natal-kick prescription, thereby producing smaller SN kicks.

Low-mass progenitors are therefore typically characterised by limited interaction during their early evolution, with mass exchange occurring primarily through stable mass transfer. In these systems, the envelope binding energy is generally sufficiently high so that an early CE phase is unlikely to be successfully ejected and often leads to a merger. The subsequent envelope mass loss associated with the TAGB or NHeGB phases can nevertheless bring the progenitors into the appropriate mass range for ECSN or lead to smaller natal kicks. As a result, these systems can retain relatively wide orbital separations. Their survival through the SN events therefore relies primarily on minimising the natal kicks they experience.

High-mass progenitors, in contrast, follow a different route to avoid binary disruption. ECSN or substantially reduced natal kicks are generally less accessible to these systems, making their survival more dependent on orbital tightening before the SN events. Their evolutionary pathways are consequently characterised by at least one CE phase, and often by multiple CE episodes, including double-CE evolution. When successfully ejected, a CE has two important effects. First, it substantially reduces the orbital separation, increasing the orbital binding energy and allowing the binary to better withstand the subsequent SN kicks. Second, it removes a significant fraction of the stellar envelope, affecting the mass of the collapsing progenitor and the amount of material ejected during the SN. In models using \textit{KICKFLAG = 2}, this reduction in the ejecta mass can also lead to smaller natal kicks, according to the adopted kick prescription.

The two families thus represent two distinct evolutionary strategies for producing BNS systems that survive the SN events. Low-mass progenitors primarily rely on envelope mass loss during their late evolutionary stages to produce ECSN or reduced natal kicks, allowing them to survive despite relatively wide orbital separations. High-mass progenitors, on the other hand, primarily rely on CE evolution to significantly reduce their orbital separations, enabling them to remain bound even when exposed to stronger SN kicks. These two mechanisms provide the main pathways through which our models efficiently produce BNS systems. Progenitors lying between these two approximate mass ranges generally lack either of these advantages. Consequently, they have a lower probability of surviving the SN events and contribute only subdominantly to the overall BNS population. Although such systems are not entirely absent from our simulations, they do not constitute a dominant formation pathway in any of the main populations considered here.

Finally, each of the two broad progenitor families is subdivided into three distinct formation channels. This further subdivision allows us to distinguish between the key evolutionary processes involved and to identify the regions of parameter space associated with each pathway. The following section describes these six channels in detail, focusing on their defining evolutionary events and main physical characteristics and observables characteristics.

\subsection{Formation channels and their parameter spaces} \label{parameter spaces}

We now describe each formation channel and its initial and BNS parameter spaces. The former describes the progenitors of the BNS systems at zero-age main sequence (ZAMS), whereas the latter describes the BNS systems at formation, right after the second SN.
In both cases we focus on the primary mass ($M_1$), the orbital separation ($a$), the mass ratio $q=M_2/M_1$ and the eccentricity $e$, as these are the quantities most closely related to observations of double neutron stars and gravitational-wave mergers. Other quantities, such as the NS spin, are drawn randomly in \textit{COSMIC} and would not allow us to discriminate between specific formation channels.

In the following, we count the number of systems of each formation channel in each metallicity bin, and then weigh the contribution of each bin with the star formation rate model of \citet{2017ApJ...840...39M}. This requires a metallicity-redshift relation, which, as discussed in Sect.~\ref{sec:merger-rates}, is highly uncertain. We therefore explore three different relations to cover different scenarios.
This weighting does not follow the evolution of the systems until merger and therefore does not describe the population at local redshift in a fully physical way. It does, however, indicate which metallicities contribute most to the parameter space of each channel. For example, if a channel evolves with metallicity, this weighting tells us which metallicities best represent the complete population formed through that channel over cosmic time. 

In the following sections, we define formation channel criteria separately for \textit{CE\_KICKFLAG=1} and \textit{CE\_KICKFLAG=2}, as the two prescriptions affect the treatment of CE phases (Appendix \ref{cosmic parameters}). For \textit{CE\_KICKFLAG=1}, we do not consider a CE event if an SN occurs during the secondary's CE phase, since the secondary NS mass is determined by its pre-CE mass and the initial separation remains unchanged. Conversely, for \textit{CE\_KICKFLAG=2}, we treat \textit{CE\_B=2} and \textit{CE\_synch=2.1} as equivalent, as this prescription effectively places the CE phase before the secondary SN.

\begin{figure*}
    \centering
    \includegraphics[width=1.0\linewidth]{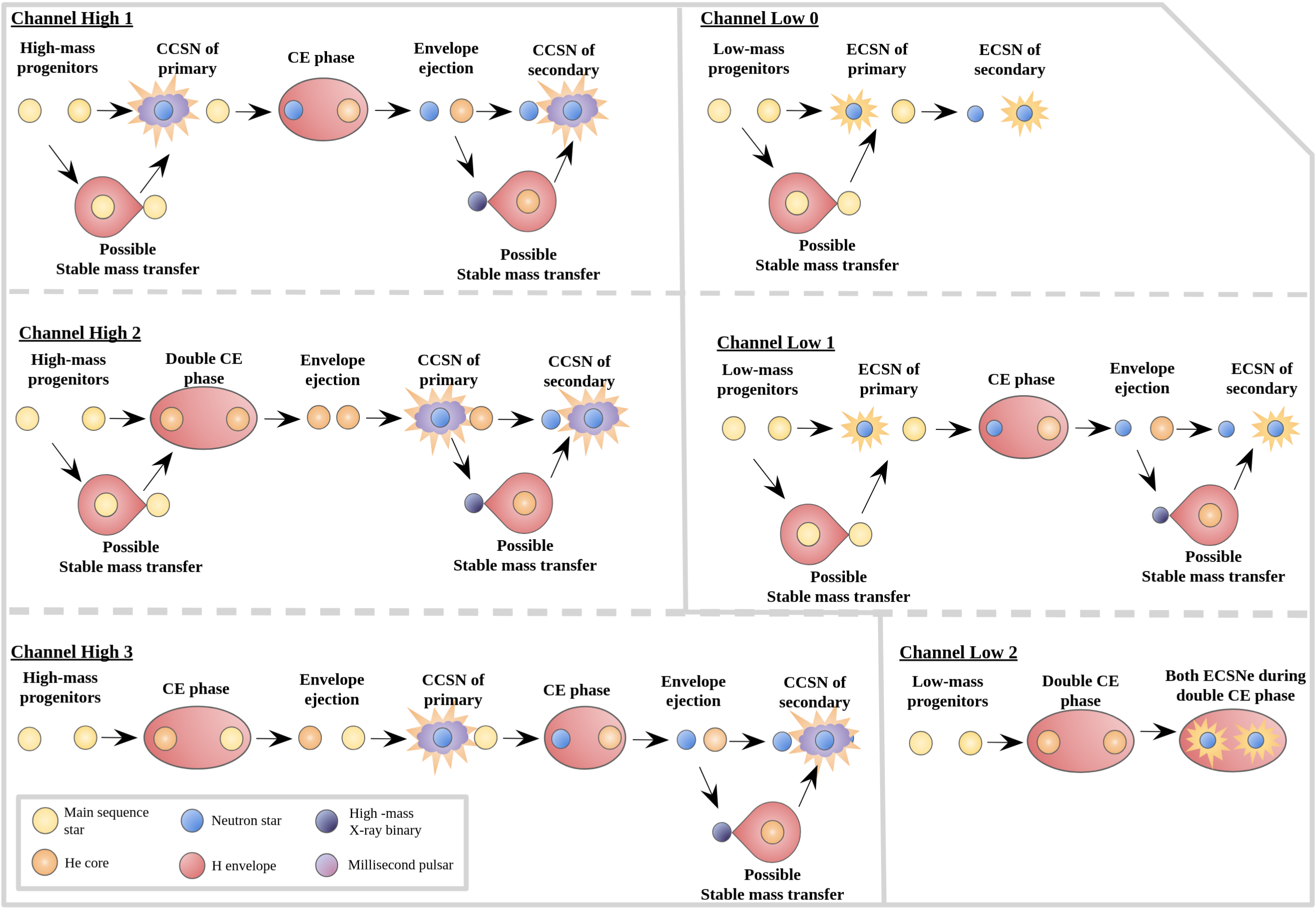}
    \caption{Schematic view of the main evolutionary events in each formation channel, including the possible mass-transfer episodes.}
    \label{fig:channels_cartoon}
\end{figure*}

\begin{figure*}
    \centering
    \includegraphics[width=0.95\linewidth]{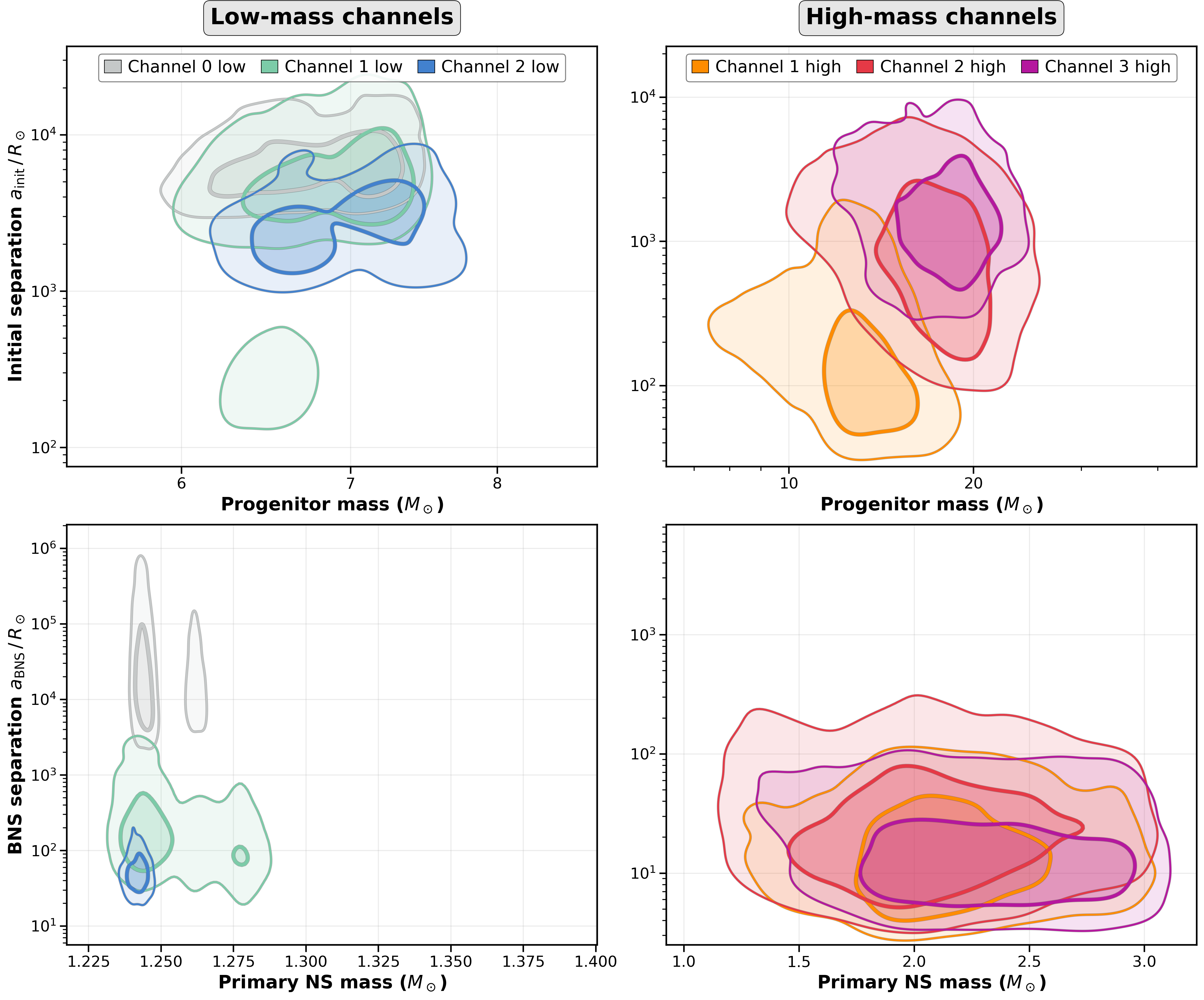}
    \caption{Initial binary (top) and BNS-at-formation (bottom) parameter spaces for low-mass (left; L0–L2) and high-mass (right; H1–H3) channels, showing primary mass and orbital separation; contours enclose 50\% (dark) and 90\% (light) of the weighted distributions. All metallicities are combined, assuming a \citet{2017ApJ...840...39M} SFR and the \textit{Madau\_pw} metallicity-redshift relation (see Appendix \ref{app:merger-rate}). Model parameters: \textit{QCFLAG = 5, CE\_KICKFLAG = 2, ALPHA = 7, KICKFLAG = 2}.
    \label{fig:parameter_spaces_merged}}
\end{figure*}

The main features of our six formation channels are represented schematically in Fig.~\ref{fig:channels_cartoon}. Their initial and BNS parameter spaces are shown in Fig.~\ref{fig:parameter_spaces_merged}, where we used a flat metallicity-redshift relation. We comment only on features that remain valid for the other metallicity-redshift relations.  Additional parameter-space projections, including the mass ratio and eccentricity, are provided in Appendix~\ref{app:Parameter_spaces}. Here, we focus on the main features that distinguish the channels.

\subsubsection{Low progenitor-mass formation channels} \label{Low progenitor-mass formation channels}


\noindent \textbf{Channel L0}: This channel involves no CE phase throughout the binary evolution. Stable MT can occur before the first SN, but it does not significantly alter the evolutionary outcome of the progenitors. The defining feature of this channel is the occurrence of either a TAGB or a NHeGB phase. The associated late-stage envelope mass loss favours the formation of ECSNe or, for \texttt{KICKFLAG}\,=\,2, reduces the ejecta mass entering the natal-kick prescription. Both effects help the binary survive the two SN events without requiring significant orbital tightening.

\noindent \textit{\textbf{Initial parameter space.}} This channel probes the lower-mass boundary for BNS formation. Since the progenitors undergo no CE phase, their initial masses are close to the minimum required for \textit{COSMIC} to produce NSs. The absence of systems below $a \simeq 1000\,R_\odot$ reflects the need for sufficiently wide orbits to avoid interaction that would lead to a CE phase when the stars reach their maximum radii during the AGB phase. The initial mass ratio is relatively permissive, typically spanning $q \simeq 0.7$--$1$. This allows the secondary to be initially less massive, while still producing a NS, potentially aided by stable MT from the primary.

\noindent \textit{\textbf{BNS parameter space.}} The NS masses are concentrated around $1.25\,M_\odot$, consistent with the predominance of ECSNe in this channel, particularly for \texttt{KICKFLAG}\,=\,1. The two distinct features in the distribution reflect the contribution of different metallicity subpopulations. The final orbital separations remain relatively large, as no CE phase is available to shrink the orbit. The BNS mass ratio is consequently close to unity, reflecting the similar NS masses produced by ECSNe.

\noindent \textbf{Channel L1}: This channel shares the early evolution of L0, with no CE before the first SN and, when present, only limited stable MT before compact-object formation. It differs through the occurrence of a CE associated with the evolution of the secondary, after the first NS has formed and before the second SN. The late envelope removal associated with the TAGB or NHeGB phase remains a defining feature of this channel. Compared with L0, the additional CE provides a mechanism for removing the secondary envelope and reducing the orbital separation before the formation of the BNS.

\noindent \textit{\textbf{Initial parameter space.}} The initial parameter space is broadly similar to that of L0, since the two channels share the same early evolutionary requirements. However, L1 also contains a small population at lower initial separations, reflecting the possibility of avoiding early CE events for low metallicity when the First Giant Branch (FGB) is skipped low mass progenitors (see section \ref{Formation channels evolution with metallicity} for more details).

\noindent \textit{\textbf{BNS parameter space.}} The NS mass distribution is similar to that of L0, with a predominance of relatively low-mass NSs. The main difference lies in the final orbital separation, which is typically smaller and extends down to approximately $10\,R_\odot$. This reflects the orbital contraction associated with the CE phase.

\noindent \textbf{Channel L2}: This channel is characterised by a double-core CE during which both progenitors lose their envelopes and both SN events occur within the CE phase. Unlike L1, the two progenitors must therefore reach their late evolutionary stages at nearly the same time. The early removal of both envelopes also truncates the growth of the stellar cores, while the CE strongly reduces the orbital separation. In our simulations, this channel is only identified for \texttt{CE\_KICKFLAG}\,=\,2, for which the treatment of SN events during a CE allows the corresponding evolutionary history to contribute to the BNS population.

\noindent \textit{\textbf{Initial parameter space.}} The primary masses are similar to, but slightly higher than, those of L0 and L1. The initial separations are concentrated between approximately $1000$ and $4000\,R_\odot$, allowing the progenitors to evolve sufficiently far before entering the double-core CE. The most distinctive constraint is the mass ratio, which is strongly peaked around $q=1$. Both stars must evolve almost synchronously to enter the double-core CE and undergo their SNe within the same interaction.

\noindent \textit{\textbf{BNS parameter space.}} The final separations are comparable to, or slightly smaller than, those of L1, reflecting the strong orbital contraction during the double-core CE. The BNS mass ratio is also very close to unity, as expected from the nearly identical evolutionary histories and similar progenitor masses required by this channel.

\subsubsection{High progenitor-mass formation channels} \label{High-mass formation channels}


Unlike the low-mass channels, high-mass progenitors do not experience either the TAGB or the NHeGB phase. They therefore generally lack the late-stage envelope mass loss that favours ECSNe or substantially reduces the ejecta mass before core collapse. Their survival instead relies more strongly on CE evolution, which removes the stellar envelopes and reduces the orbital separation before the SN events.

\noindent \textbf{Channel H1}: This channel is characterised by a single CE phase occurring between the first and second SNe, with no preceding CE. Stable MT may occur before the first SN, but it is not required. Its evolutionary sequence is therefore similar to L1 in terms of the timing of the CE, but differs in the progenitor masses and their late stellar evolution. In particular, the absence of the TAGB and NHeGB phases means that the progenitors generally retain more massive envelopes until the SN events. The resulting CCSNe are therefore typically associated with stronger natal kicks, making survival of the first SN a particularly important constraint: the binary must remain bound before the CE can reduce its separation and help it survive the second SN. \\

\noindent \textit{\textbf{Initial parameter space.}} H1 occupies a broad region of the initial parameter space, with no particularly restrictive requirement on the initial mass ratio or separation. It extends to substantially lower separations than any other channel. This is partly related to the evolution of such massive stars, which can avoid the FGB and interact at earlier evolutionary stages. The minimum separation is then set by the stellar radii at the onset of interaction, below which the stars enter contact and a CE phase becomes unavoidable.

\noindent \textit{\textbf{BNS parameter space.}} The NS masses span a broad range, reflecting the variety of progenitor masses and the absence of a strong preference for ECSNe. As for the other high-mass channels, the final separations are concentrated around the minimum values compatible with CE survival. The resulting distribution is therefore broadly similar to other high-mass formation channels despite their different evolutionary sequences.

\noindent \textbf{Channel H2}: This channel is characterised by an early double-core CE, occurring before the formation of the first compact object. Both progenitors lose their envelopes during the same interaction. This early envelope removal has two important consequences: it substantially reduces the orbital separation and truncates the growth of both stellar cores allowing systems to fall into the NS mass range.

\noindent \textit{\textbf{Initial parameter space.}} The distribution in the primary-mass--separation plane is relatively broad, indicating that the double-core CE can occur over a wide range of initial masses and separations. The strongest constraint is the initial mass ratio, which is strongly concentrated around unity. Both progenitors must evolve sufficiently synchronously to enter the double-core CE before the formation of the first compact object.

\noindent \textit{\textbf{BNS parameter space.}} The NS masses span a broad range, from approximately $1.25$ to $3\,M_\odot$. The final separations are similar to those of the other high-mass channels, as they are primarily determined by the balance between orbital contraction and binary survival during the CE phase.

\noindent \textbf{Channel H3}: This channel involves two distinct CE phases: an initial single-core CE before the first SN, followed by a second CE between the two SNe. The first interaction strips the primary progenitor, while the second removes the envelope of the secondary and further reduces the orbital separation before its collapse. Unlike H2, the two CE phases occur at different evolutionary stages, separated by the first SN. This requires the two progenitors to evolve at sufficiently different rates for the interactions to occur sequentially rather than as a double-core CE.

\noindent \textit{\textbf{Initial parameter space.}} The primary mass is typically around $20\,M_\odot$. The distribution in the primary-mass–
separation plane is more sharply peaked than for the other high-mass channels. The initial mass ratio is relatively permissive, with most systems concentrated around $q\simeq0.8$, consistent with the need for the two progenitors to reach their CE phases at different times. Initial separations are generally above $100\,R_\odot$. This requirement reflects the substantial orbital contraction associated with two successive CE phases.

\noindent \textit{\textbf{BNS parameter space.}} The NS masses extend to relatively high values and span a broad range. The final separations and mass ratios are also more widely distributed than in channels requiring nearly equal-mass progenitors. This diversity reflects the broader range of initial mass ratios and the different orbital configurations that can survive the two successive CE phases.

The evolutionary-sequence criteria used to assign systems to each formation channel are provided in Appendix~\ref{app:formation channels caracterization}.

\section{Formation efficiency} \label{Formation efficiency}

We now examine the formation efficiency $\eta$ (see Section \ref{sec:merger-rates}) as a function of metallicity. We study the relative contribution of each channel and its evolution with metallicity.

\subsection{Impact of binary parameters}

\begin{figure*}
    \centering
    \includegraphics[width=0.95\linewidth]{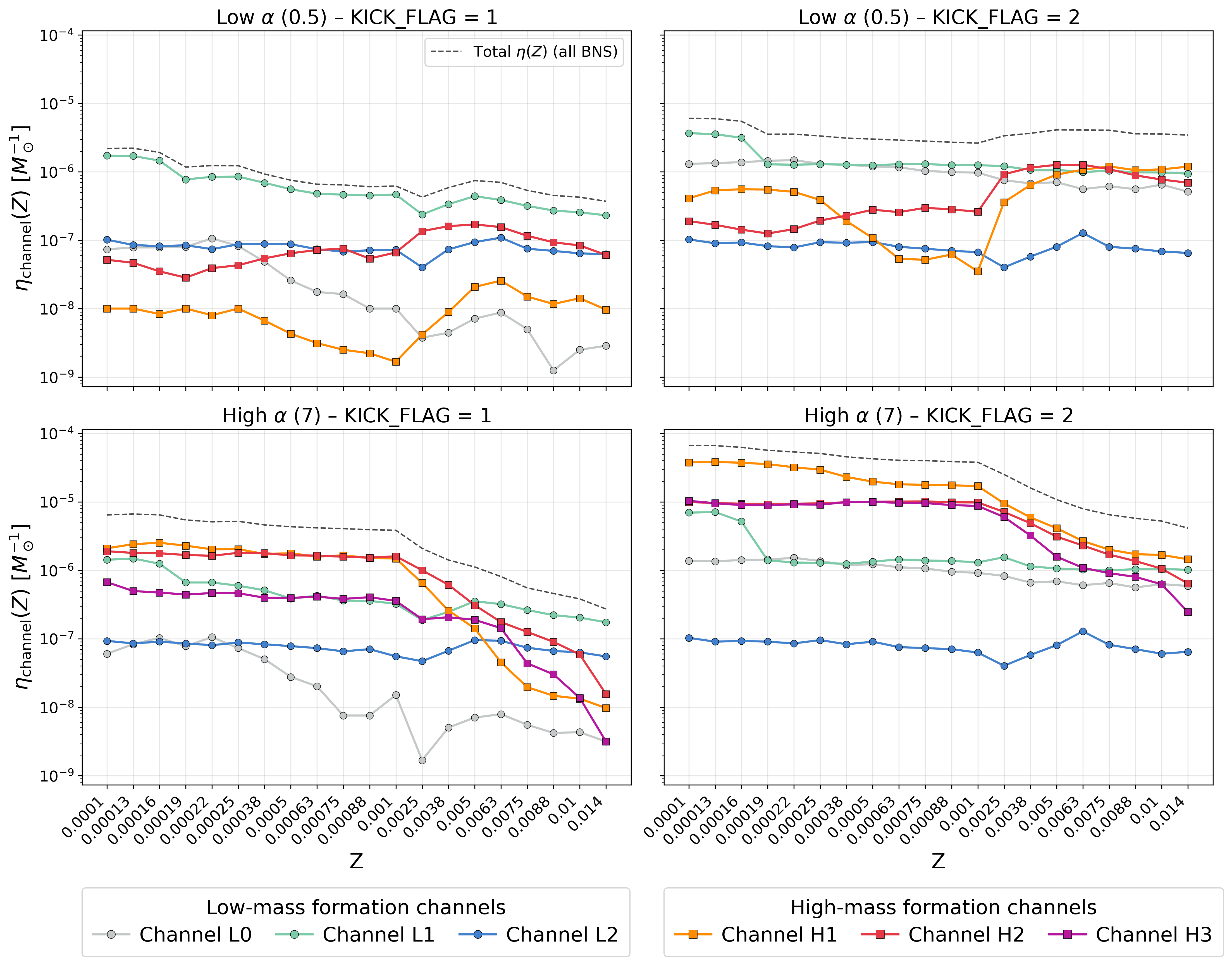}
    \caption{Formation efficiency $\eta$ as a function of metallicity for each formation channel (coloured lines) and for the total population (dashed black line). \emph{Left:} \texttt{KICKFLAG}\,=\,1; \emph{Right:} \texttt{KICKFLAG}\,=\,2. Each column shows the lowest and highest values of \texttt{ALPHA} with \texttt{ALPHA = 0.5} and \texttt{7}.  All models adopt a Chabrier IMF, $\texttt{QCFLAG}=5$, and $\texttt{CE\_KICKFLAG}=2$}
    \label{fig:formation efficiencies}
\end{figure*}

We first look at how the binary parameters affect the relative dominance of the formation channels. Figure~\ref{fig:formation efficiencies} shows the formation efficiencies of four models, obtained by varying the parameters with the largest impact on this quantity (see Appendix \ref{cosmic parameters} and \citet{venet2026binaryneutronstarpopulations} for more details). The left column shows the lowest and highest values of \texttt{ALPHA} for fixed \texttt{KICKFLAG}\,=\,1, and the right column the same for fixed \texttt{KICKFLAG}\,=\,2. Each coloured line is a formation channel, and the total formation efficiency is shown as the dashed black line.

Throughout our entire BNS population grid, the models that can reach the highest formation efficiencies are dominated by high progenitor-mass channels, especially H1 and H2. This maximum of $\eta$ happens for low kicks and high \texttt{ALPHA} values. A high \texttt{ALPHA} allows more high-mass systems to survive their early CE events instead of merging, so more systems go through a CE and emerge as tight binaries that have lost their envelope. Such systems are better suited to survive strong SN kicks associated with CCSNs.

We now focus on the impact of the two main parameters explored in our grid. First, as the \textit{ALPHA} value increases we observe a drop in the relative contribution to $\eta$ of low-mass formation channels. A low \texttt{ALPHA} drastically reduces the ability of high-mass systems to survive their early CE events. In contrast, channels L0, L1 and L2 either undergo no CE or only a CE at late evolutionary stages. So, while low-mass progenitors show only small variations in their evolution with $Z$ as the \texttt{ALPHA} value increases, the high-mass formation channels greatly increase their formation efficiency, thus lowering the contribution of low-mass formation channels. 

Second, \texttt{KICKFLAG}\,=\,2 models favour high-mass channels. As described in Sect.~\ref{broad formation channels categories}, high-mass formation channels usually go through CCSNs that are characterized by stronger kicks than ECSNs associated with low-mass formation channels. Contrary to the \texttt{KIKCLFAG  = 1} prescription, for \textit{KICKLFAG = 2} the kick strength depends on the envelope mass (see Appendix \ref{cosmic parameters}). This allows the systems that go through CE events to greatly increase their ability to survive binary disruption by both reducing their initial separation and envelope masses before the SNe onset, thus increasing the formation efficiency of high-mass formation channels.

\subsection{Formation channels evolution with metallicity}
\label{Formation channels evolution with metallicity}
We now examine how the relative contributions of the different formation channels vary with metallicity and compute the fraction of models in which a given channel contributes the most to BNS formation (see a detailed discussion in Appendix~\ref{app:formation_efficiency}).


The first feature is related to the FGB phase for low progenitor-mass stars. In \textit{COSMIC}, stars that are massive enough ignite helium in their core before reaching the FGB. Following \citet{2000MNRAS.315..543H}, this mass threshold  depends on metallicity as

\begin{equation}
    M_{\rm FGB} = \frac{13.048\,(Z/0.02)^{0.06}}
    {1 + 0.0012\,(0.02/Z)^{1.27}}.
    \label{eq:MFGB}
\end{equation}

Low-mass progenitors exceed this mass threshold, and hence skip the FGB, for $Z \leq 1.6\times10^{-4}$. At $Z \geq 1.9\times10^{-4}$, they instead evolve through the FGB \citep[see][for more details]{venet2026binaryneutronstarpopulations}.
Specifically, the L1 low-mass channel depends strongly on this effect. Some of the systems in this channel have very low initial separations, which usually lead to an early mass transfer. If this mass transfer happens during the FGB of the donor, it is likely to lead to an early CE phase and an early merger. The skip of the FGB is then a key feature in order for channel L1 to produce BNS systems efficiently. This dependence on SSE is visible in Fig.~\ref{fig:formation efficiencies}, where channel L1 (green curve) experiences an important drop in $\eta$ for metallicities above $Z = 1.9\times10^{-4}$. Indeed, we find that L1 is the dominant channel at $Z = 1\times10^{-4}$ for the largest fraction of models, however at $Z = 1.9\times10^{-4}$, this fraction drops to $15\,\%$ (see table \ref{tab:dominant_channels_all_models_zevol} in the appendix). 

We identify another feature between $Z=0.001$ and $Z=0.0075$. In this range, both the total formation efficiency and the efficiency of every channel change substantially. This can be explained by SSE: the stellar radii, which depend on the evolutionary phase and on the mass of the star, change considerably with metallicity which induces different constraints for both low-mass and high-mass formation channels. This effect is explained in detail in \citet{venet2026binaryneutronstarpopulations}. Here we only describe its main consequences for the combinations of binary parameters we consider.

In this metallicity range the radii of high-mass progenitors increase rapidly, so the initial separation required for the same interaction to occur at a similar stellar phase also increases. Two phenomena then compete. On the one hand, a larger initial separation, needed for example to obtain a double CE, allows more systems to survive this event, since they start from a wider orbit. On the other hand, we lose systems because we move away from the peak of the initial separation distribution of \citet{2012Sci...337..444S}. The balance between the two depends on \texttt{ALPHA}. For low \texttt{ALPHA}, most systems do not survive the CE, so increasing the initial separation is beneficial and the formation efficiency increases. As \texttt{ALPHA} rises, more and more systems already survive the CE, so they gain less from this increase, while the loss of systems due to the separation distribution remains. For very high \texttt{ALPHA}, the formation efficiency therefore drops strongly at high metallicity because of the separation distribution. This is visible in the behaviour of the high-mass channels for high and low \texttt{ALPHA} in Fig.~\ref{fig:formation efficiencies}. For low \texttt{ALPHA}, the widening of the recquired initial separation is even more beneficial for H1 than for H2. As seen in Sect.~\ref{High-mass formation channels}, H1 tends to occupy regions with very low initial separations, so increasing the minimum initial separation required for the same interactions allows more of its systems to survive. This is why we see a switch of dominance between H2 and H1 between the low and high \texttt{ALPHA} values in Table~\ref{tab:dominant_channels_Z} in the Appendix.

For the low progenitor-mass channels, the SSE evolution is even more complicated, with a peak in the radii of most stellar phases at $Z=0.0025$ and an increase again at higher metallicities. For \texttt{KICKFLAG}\,=\,1, the low-mass channels evolve in the opposite way to the radii. For \texttt{KICKFLAG}\,=\,2, the effect is much weaker and these channels follow a more monotonic trend, since the systems do not need to fall exactly within the ECSN mass range to have low kicks that limit binary disruption. The low-mass channels therefore show a complex behaviour for \texttt{KICKFLAG}\,=\,1 and a more monotonic one for \texttt{KICKFLAG}\,=\,2. At high metallicities low-mass channels can become dominant at the highest metallicities. This requires a low \texttt{ALPHA}, which greatly reduces the importance of the high-mass channels, and \texttt{KICKFLAG}\,=\,1, provided the high-mass channels do not dominate too strongly over the low-mass ones (these conditions are met in the bottom-left panel of Fig.~\ref{fig:formation efficiencies}). This explains the increase of around $10\,\%$ of channel L1 dominance in Table~\ref{tab:dominant_channels_Z} in the Appendix between $Z=0.001$ and $Z=0.014$.

\section{Merger rate} \label{merger rates analysis}

We now discuss the cosmological merger rate, computed as described in Sect.~\ref{sec:merger-rates}. We focus on the relative contribution of the different formation channels to the total merger rate, rather than on the total merger rate itself. The effect of the binary parameters and of the metallicity-redshift relation on the latter is discussed in full in \citet{venet2026binaryneutronstarpopulations}.

\subsection{Main parameters impact on the formation channels}

\begin{figure*}
    \centering
    \includegraphics[width=0.95\linewidth]{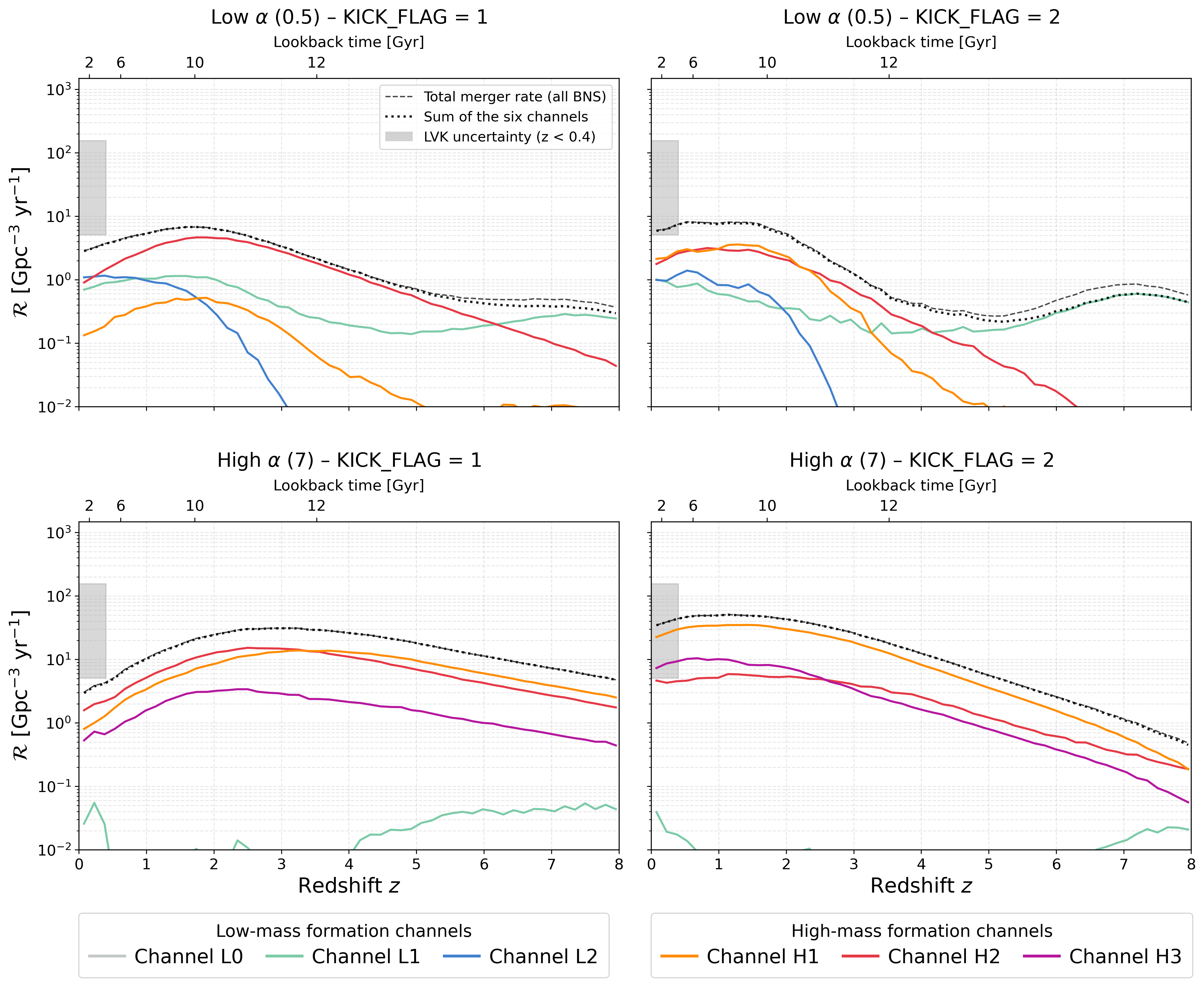}
    \caption{Redshift evolution of the BNS merger-rate density for the six formation channels considered in this study. The four panels show different combinations of common-envelope efficiency and natal-kick prescriptions: $(\alpha, \texttt{KICKFLAG}) = (0.5,1)$ (top left), $(1.0,2)$ (top right), $(7,1)$ (bottom left), and $(7,2)$ (bottom right). All models adopt a Chabrier IMF, $\texttt{QCFLAG}=5$, and $\texttt{CE\_KICKFLAG}=2$. The coloured solid curves show the merger-rate contributions from the three low-mass channels (L0--L2) and the three high-mass channels (H1--H3). The black dashed curve represents the total merger rate of the BNS population, while the black dotted curve shows the sum of the six channel contributions. The grey shaded area
    represents the LVK uncertainty band for detected BNS mergers, as reported by \citet{theligoscientificcollaboration2026gwtc50populationpropertiesmerging} }.
    \label{fig:merger_rate_two_rows}
\end{figure*}

Fig.~\ref{fig:merger_rate_two_rows} shows the cosmological merger rates of four similar models that only differ in their \texttt{ALPHA} values and \texttt{KICKFLAG} prescriptions.  The first column has \texttt{KICKFLAG}\,=\,1 and the second \texttt{KICKFLAG}\,=\,2. From top to bottom, the rows correspond to \texttt{ALPHA}\,=\,0.5 and 7.

In the models shown, the cosmological merger rate is dominated by the high-mass channels. This is also true for most of our models as  a minimum of $\boldsymbol{91.7\,\%}$ of models are dominated by high-mass formation channels regardless of the metallicity-redshift relation considered (see Table \ref{tab:dominant_channels_all_models_zevol}). This is coherent as high-mass formation channels systematically go through at least one CE event that greatly reduces their initial separation and thus shortens the merger time (see Sect.~\ref{High-mass formation channels} and Table \ref{tab:dominant_channels_Z}).

We now look at the impact of the binary parameters on the individual channels. First, the contribution of high-mass channels increases with \texttt{ALPHA}. This is particularly true for H1 as it is characterized by the lowest initial separations of the high-mass channels, as described in Sect.~\ref{parameter spaces} and these systems will therefore benefit particularly from an increase of \texttt{ALPHA} that will allow for less mergers during the CE phase.

Second, \texttt{KICKFLAG}\,=\,2 models seem to favour channels H1 and H3 over H2. H2 has a double CE before the first SN, which strongly reduces the separation before SN1. SN1 is usually a CCSN and, for \texttt{KICKFLAG}\,=\,1 the kick will be substantial, so this reduction is highly needed in order for the binary to survive. In contrast, H1 has a single CE, between SN1 and SN2, so the binary must survive the first CCSN without any prior reduction of the separation. This is not a major issue for \texttt{KICKFLAG}\,=\,2, where the kicks depend on the ejected mass, which can be minimal for H1 if efficient stable mass transfer occurs before SN1. It is a serious issue for \texttt{KICKFLAG}\,=\,1, which does not include this dependence.

\subsection{Metallicity-redshift relation}

We now examine the effect of the metallicity-redshift relation.
Specifically, we compute the merger rate of our 72 models for each of the three relations. In each case, we keep the models whose local merger rate (at the redshift closest to $z=0$) is compatible with the updated BNS merger rate of \citet{theligoscientificcollaboration2026gwtc50populationpropertiesmerging}. We then identify the dominant channel of each retained model, and the dominance of a channel is the fraction of retained models in which it dominates (see Appendix~\ref{app:met-z-relation} for more details). No model is compatible with the \texttt{MandF2017} prescription, so only the \texttt{Linear} and \texttt{Madau\_pw} relations appear in the table and in the rest of this section.

We find that H1 dominates in $54.6\,\%$ of the models for \texttt{Linear}, whereas H2 dominates in $56.5\,\%$ for \texttt{Madau\_pw}. This shows that channel dominance depends strongly on the metallicity-redshift relation.

Remarkably, H2 and H1 are also the only channels that dominate among the  LVK data compatible models. H1 dominates $\boldsymbol{81.5\,\%}$ of compatible models for the \texttt{Linear} relation while H2 dominates $\boldsymbol{81\,\%}$ of compatible models for the \texttt{Madau\_pw} relation. While H3 still contributes by around 10 \% of the overall merger rate per model (see \ref{tab:mean_channels_lvk_zevol} in the appendix), these results suggest that  H1 and H2 are the most efficient both at producing BNS that merge within a Hubble time and at making them merge quickly, and that they are the channels in our models best able to explain current observationnal data provided by \citet{theligoscientificcollaboration2026gwtc50populationpropertiesmerging}. 

\section{Discussion and conclusions}
\label{section:discussion}

In this work we have introduced an automatic and flexible method to extract formation channels from dense BNS population grids. It encodes each binary as a sequence of flags describing key evolutionary events, rather than its initial conditions or timescales. Defining channels from specific evolutionary phases, is at the core of many studies, carried out with a wide range of population-synthesis codes and for different compact-object populations \citep{2018MNRAS.481.4009V,Broekgaarden2021,Iorio_2023,Stevenson_2022,2019MNRAS.490.3740N}. An automatic classification similar to ours, also based on binary-interaction flags, has been implemented in the population-synthesis code \texttt{POSYDON} \citep{andrews2025posydonversion2population}. Applied to 72 \textit{COSMIC} models across 20 metallicity bins, our method identifies six channels that describe on average $97.4\,\%$ of all BNS ($98.6\,\%$ of merging systems). This shows that a small set of channels is sufficient to describe a dense grid of BNS populations. Thanks to its flexibility, the method can be applied to any compact-object population simulated with \textit{COSMIC}, such as binary black holes or neutron star--black hole binaries, provided that its formation is driven by binary interactions \citep{Mandel_2022,Mapelli_2021}. This would allow direct and systematic comparisons between populations, highlighting both the channels they share and their key differences \citep{Broekgaarden_2022}. Our analysis revealed several noteworthy features.

First, all our populations are described by two broad families of channels, distinguished by the occurrence of the TAGB and NHeGB phases (Sect.~\ref{broad formation channels categories}). Low progenitor-mass channels (L0--L2) avoid binary disruption through envelope mass loss, which brings the progenitors into the ECSN mass range or reduces their natal kicks. High progenitor-mass channels (H1--H3) rely instead on CE evolution to shrink the orbit before the SNe. The first family of formation channels is consistent with observations of Galactic double neutron stars whose properties suggest low-ejecta, low-kick supernovae, as expected for ECSN \citep{2016MNRAS.456.4089B}. The second family, in contrast, is compatible with the formation scenarios proposed for gravitational-wave-detected BNS mergers, such as GW190425, which involve more massive neutron stars and a common-envelope phase that substantially reduces the orbital separation prior to the second SN \citep{Kruckow2020}. This dichotomy is also the easiest to recover from observations, as the two families occupy different regions of both the initial and the BNS $(M_1, a, q)$ parameter spaces (Sect.~\ref{parameter spaces}). Distinguishing individual channels is more difficult. In the initial parameter space, L2, H2 and H3 occupy specific regions or are restricted along at least one dimension, whereas the other channels overlap strongly and would require a very large number of systems to be separated, especially in a mixed population. In the BNS parameter space, the issue is more severe: with the \texttt{remnantflag} prescription of \citet{2012ApJ...749...91F}, the NS mass distribution of high-mass channels becomes very broad, and their final separations are all set by CE survival and therefore similar. Most of the information on the evolutionary history is thus lost at the end of the evolution, and only the two main families remain distinguishable. More physically motivated remnant-mass prescriptions linking pre-supernova progenitor properties to both NS masses and natal kicks \citep{Mandel_2020} could help recover part of this information, making the inference of formation channels from observed BNS populations more realistic.

The six formation channels identified in our study are also qualitatively consistent with evolutionary pathways reported in several studies using different population-synthesis codes and physical prescriptions. \citet{Iorio_2023} identify four formation channels in their \textit{SEVN} populations. Their Channel I, involving stable MT before the first SN followed by a CE between the two SNe, accounts for approximately $60\%$ of their merging BNS population and broadly resembles our H1 and L1 channels. Their Channels III and IV involve a CE before the first SN, leaving respectively one stripped star and one H-rich star, or two stripped stars. The latter is particularly reminiscent of our H2 channel. \citet{2018MNRAS.481.4009V} identify two dominant formation channels for Galactic DNSs. Channel I involves stable MT before the first SN, followed by a CE and stable Case BB MT before the second SN. Channel II instead involves an early double-core CE followed by stable MT episodes. These channels share the main evolutionary features of our H1/L1 and H2 channels, respectively. \citet{Chruslinska_2017} propose a reference model for merging BNS formation involving stable MT, an ECSN of the primary, a CE phase, followed by stable MT and a CCSN of the secondary. This sequence combines features of our L1 and H1 channels, particularly the ECSN of the primary characteristic of L1 and the subsequent CE-driven orbital shrinkage characteristic of H1. Finally, \citet{Andrews_2015} identify three formation channels for Galactic DNSs. Channel I involves a CE after the first SN, followed by an Fe-core-collapse SN. Channel II follows a similar evolution but includes stable Case BB MT before the second SN. Channel III also involves stable Case BB MT, but ends with an ECSN, producing lower natal kicks and less eccentric DNS systems. These channels share evolutionary features with our H1/L1 channels, while Channel III is particularly relevant to L1. Overall, despite differences in channel definitions, these studies identify similar combinations of stable MT, CE evolution and SN mechanisms.

A second important result is the dependence of the relative importance of the channels on the binary parameters, in particular \texttt{ALPHA} and \texttt{KICKFLAG} (Sect.~\ref{Formation efficiency}) in accordance to previous studies \citep[e.g.][]{Santoliquido_2020,Kruckow_2021,Vigna_G_mez_2025}. A high \texttt{ALPHA} allows more high-mass systems to survive their CE phases, so that H1, H2 and H3 dominate the formation efficiency of the models with the highest yields. The two kick prescriptions act differently. With \texttt{KICKFLAG}\,=\,1, systems must fall in the narrow ECSN mass range to receive low kicks, which requires specific evolutionary phases. With \texttt{KICKFLAG}\,=\,2, any substantial loss of envelope mass reduces the kick, which favours CE-driven channels and increases the number of efficient channels. Both parameters remain among the most uncertain aspects of binary evolution, such as in \citet{Ricker_2018}, so better constraints on them would directly reduce the degeneracy between the channels that dominate a given observable.

We have also identified two features in the metallicity dependence of the formation efficiency that can be linked to specific stages of single-star evolution. The first is the skip of the FGB by low-mass progenitors below $Z = 1.9\times10^{-4}$, on which channel L1 depends. The second is the evolution of stellar radii between $Z=0.001$ and $Z=0.0075$, which shifts the initial separations required for each interaction and changes the dominance of the channels depending on \texttt{ALPHA} and \texttt{KICKFLAG}. Both are, however, tied to the stellar-evolution prescriptions of our version of \textit{COSMIC}, and their magnitude, and even their existence, may differ in other codes or in other versions of the same code.

Third, the cosmological merger rate is dominated by high-mass channels in most of our models. These channels undergo at least one CE that strongly reduces their separation and thus their merger time, whereas L1 is the only low-mass channel to achieve a comparable reduction and is efficient only at very low metallicity. The dominant channel nevertheless depends on the metallicity-redshift relation. Among the models compatible with the GWTC-5.0 local merger rate, H1 dominates in $81.5\,\%$ of them for the \texttt{Linear} relation, whereas H2 dominates in $81\,\%$ for \texttt{Madau\_pw} (both defined in section \ref{app:merger-rate}). For the \texttt{MandF2017} metallicity-redshift relation no model was compatible with GWTC-5.0.  Together, H1 and H2 account for $86$--$90\%$ of the mean local merger rate.

The robustness of these results, including the metallicity trends and parameter-space distributions discussed above, must be assessed in the context of the substantial uncertainties affecting population-synthesis models. Predicted merger rates can vary by several orders of magnitude across studies \citep{broekgaarden2026lowerratesclaimsbinary}, reflecting differences in both single-star and binary evolution prescriptions. In particular, differences between stellar models can affect the onset and outcome of binary interactions \citep{2022ApJS..258...34R}, potentially influencing features such as the metallicity-dependent formation efficiencies, first-giant-branch skipping and SNe during CE evolution. The treatment of CE evolution itself remains highly uncertain, particularly regarding envelope ejection and binary survival \citep{2002MNRAS.329..897H,2011MNRAS.411.2277D,Nelemans2005,Ivanova_2013}. Nevertheless, its importance for the formation of merging compact-object binaries is supported by recent population-synthesis studies \citep{Broekgaarden_2026}. We therefore consider the predominance of high-mass, CE-mediated formation channels in our merging populations to be a more robust result than the exact metallicity dependence, fractional contributions of individual channels or relative dominance between H1 and H2. The detailed morphology of the parameter spaces should likewise be tested against different stellar and binary evolution prescriptions.

A natural next step is to repeat this analysis with the updated \textit{COSMIC-METISSE}, which includes a more refined treatment of single-star evolution \citep{2020MNRAS.497.4549A}. Since our method is not specific to BNS, it could also be extended to BBH and NSBH populations \citep{Broekgaarden2021,Stevenson_2022}, enabling systematic comparisons between population-synthesis codes.

In conclusion, further progress in discriminating between channels will require both more and different observations. Next-generation detectors such as ET , expected to detect up to $\sim 10^5$ BNS mergers per year, would give access to the redshift evolution of the rate and of the source parameters, and could allow us to distinguish individual channels in the observed population. Other observables could also probe different parts of the BNS parameter space: Galactic double neutron stars, for instance, have different separation requirements from merging systems. Combining these probes, together with better constraints on \texttt{ALPHA}, \texttt{KICKFLAG} and the metallicity-redshift relation, would be the most promising way to lift the degeneracies highlighted in this study.

\begin{acknowledgements}

This project was provided with computing HPC and storage resources by GENCI at IDRIS thanks to grants AD010416184 and AD010416184R1 on the supercomputer Jean Zay’s CSL partition. This work made use of the Infinity cluster, hosted by the Institut d’Astrophysique de Paris, on which some of the simulations were run and post-processed. The authors warmly thank S. Rouberol for running it smoothly. The authors thank M. Zevin and K. Breivik for useful discussions and the entire COSMIC team for making the code publicly available. This study is part of the EVOLVE project (ANR-24-CE31-3262-01, PI: I. Dvorkin), funded by the Agence Nationale de la Recherche (ANR). 

\end{acknowledgements}


\bibliographystyle{aa}
\bibliography{ref}   

\newpage
\appendix
\raggedbottom
\section{\textit{COSMIC parameters description}} \label{cosmic parameters}

The efficiency of common-envelope (CE) ejection is controlled by the \textbf{ALPHA} parameter, which describes the fraction of orbital energy available to unbind the stellar envelope. We investigate six values: $0.5,\,1.0,\,1.5,\,3.0,\,5.0,$ and $7.0$, covering a broad range of CE efficiencies. These prescriptions account for cases in which only part of the orbital energy contributes to envelope ejection, the full orbital energy budget is available, or additional energy sources, such as internal or recombination energy, assist in unbinding the envelope \citep{2008ASSL..352..233W,Li_2026}. In particular, we extend our parameter space to values of \textit{ALPHA} well above unity, motivated by studies suggesting that high CE efficiencies may be necessary to reproduce the observed BNS merger rates. Such high values may either reflect the contribution of additional energy reservoirs during envelope ejection or point to limitations of the $\alpha - \lambda$ formalism \citep[see][]{Chu_2021,2021MNRAS.502.4877S,deng2024formationdoubleneutronstars,Li_2026,2023MNRAS.526.2210S,Chattaraj_2026}.

Supernova natal kicks constitute another major source of uncertainty in binary evolution, as they can significantly affect binary survival and the subsequent formation of BNSs. We investigate two alternative prescriptions through the \textbf{KICKFLAG} parameter. For \textit{KICKFLAG = 1}, we use the standard \textit{COSMIC} prescription, which assigns natal kicks according to a bimodal distribution. Neutron stars formed through Fe core-collapse supernovae (CCSN) receive kicks drawn from a Maxwellian distribution with dispersion $\sigma$, while reduced kicks are applied to neutron stars formed through electron-capture supernovae (ECSN) and ultra-stripped supernovae (USSN), following \citet{2005MNRAS.360..974H}. We adopt the default \textit{COSMIC} values, namely $\sigma_{\rm CCSN}=265\,\mathrm{km\,s^{-1}}$ and $\sigma_{\rm ECSN}= \sigma_{\rm USSN}=20\,\mathrm{km\,s^{-1}}$. However, \citet{Disberg_2025} highlighted an inconsistency in \citet{2005MNRAS.360..974H}, arguing that the resulting Maxwellian distributions, peaking at approximately $400 \ \mathrm{km.s^{-1}}$ for CCSNe and $30 \ \mathrm{km.s^{-1}}$ for ECSNe, favour higher kick velocities than suggested by observations. Despite this tension, these kick amplitudes remain compatible with observational constraints and provide a prescription characterised by relatively strong supernova kicks.

As an alternative, \textit{KICKFLAG = 2} implements the prescription of \citet{2020ApJ...891..141G}, in which kicks are first sampled from a Maxwellian distribution with dispersion $\sigma$ and subsequently scaled according to the masses of the remnant and the ejected material. We adopt their fiducial parameters, $m_{\rm NS} = 1.2\ M_\odot$ and $m_{\rm ej} = 9\,M_\odot$, and follow their Eq.~(1). In this approach, the resulting kick velocities are reduced in systems that undergo substantial mass loss before the supernova, leading to systematically weaker kicks than in the standard prescription.

The stability of mass transfer (MT) is governed by the critical mass ratio at which mass transfer becomes dynamically unstable, parametrised by \textbf{QCFLAG}. This parameter therefore affects whether a system undergoes a CE phase, which can substantially shrink the orbital separation and enable a BNS to merge within a Hubble time. We consider three prescriptions: \textit{QCFLAG = 1}, based on \citet{2002MNRAS.329..897H}, with the prescriptions of \citet{1987ApJ...318..794H} adopted for GB/AGB stars; \textit{QCFLAG = 3}, following \citet{2014A&A...563A..83C}, again using \citet{1987ApJ...318..794H} for GB/AGB stars; and \textit{QCFLAG = 5}, following \citet{2019MNRAS.490.3740N}. This set of prescriptions allows us to explore different assumptions for MT stability across the stellar types relevant to BNS formation.

Finally, the \textbf{CE\_kickflag} parameter controls how supernova natal kicks are treated when the explosion takes place during a CE phase. In particular, it determines whether stellar masses and orbital separations are evaluated before or after the CE evolution. We consider two prescriptions: \textit{CE\_kickflag = 1}, which uses pre-CE stellar masses and orbital separations, and \textit{CE\_kickflag = 2}, which instead adopts their post-CE values. This distinction allows us to assess the impact of coupling the natal kick prescription to the evolutionary changes occurring during the CE phase.

\vspace{-0.4cm}

\begin{table}
\centering
\caption{Summary of the population-synthesis parameters explored and fixed assumptions used in this study.}
\label{tab:model_parameters}
\renewcommand{\arraystretch}{1.4}
\setlength{\tabcolsep}{4pt}

\begin{tabularx}{\columnwidth}{@{}p{1.8cm} c X@{}}
\hline\hline
Parameter &
Number of values &
Values / description \\
\hline

\multicolumn{3}{@{}l}{\textbf{Explored parameters}} \\
\hline

Metallicity grid ($Z$) &
20 &
$Z = 10^{-4},\, 1.3\times10^{-4},\, 1.6\times10^{-4},\, 
1.9\times10^{-4},\, 2.2\times10^{-4},\, 2.25\times10^{-4},\, 
3.8\times10^{-4},\, 5\times10^{-4},\, 6.3\times10^{-4},\, 
7.5\times10^{-4},\, 8.8\times10^{-4},\, 10^{-3},\, 
2.5\times10^{-3},\, 3.8\times10^{-3},\, 5\times10^{-3},\, 
6.3\times10^{-3},\, 7.5\times10^{-3},\, 8.8\times10^{-3},\, 
10^{-2},\, 1.4\times10^{-2}$ \\

QCFLAG &
3 &
Flags: 1, 3, 5 \\

ALPHA &
6 &
Values: 0.5, 1.0, 1.5, 3.0, 5.0, 7.0 \\

KICKFLAG &
2 &
Flags: 1, 2 \\

CE\_kickflag &
2 &
Flags: 1, 2 \\

\hline
\multicolumn{3}{@{}l}{\textbf{Sampling and orbital prescriptions}} \\
\hline

IMF model &
-- &
Chabrier IMF \citep{2003PASP..115..763C} \\

$P_{\rm orb}$ distribution &
-- &
\texttt{sana12} \citep{2012Sci...337..444S} \\

Eccentricity distribution &
-- &
\texttt{sana12} \citep{2012Sci...337..444S} \\

\hline
\multicolumn{3}{@{}l}{\textbf{Other fixed parameters}} \\
\hline

remnantflag &
-- &
4 \citep{2012ApJ...749...91F} \\

$Z_{\odot}$ &
-- &
0.014 \\

windflag &
-- &
Model 3  \mbox{(\citet{2001A&A...369..574V}}; \mbox{\citet{2005A&A...442..587V})} \\

\hline\hline
\end{tabularx}
\end{table}

\section{Cosmological merger-rate calculations}
\label{app:merger-rate}

\subsection{Merger-rate formalism and population-synthesis inputs}

The cosmological merger-rate density at redshift $z$ is computed by convolving the cosmic star formation history with the metallicity-dependent merger efficiency and delay-time distribution of our simulated populations. Following the formalism implemented in \textit{cosmoRate} \citep{2020ApJ...898..152S,2021MNRAS.502.4877S}, the merger-rate density is given by

\begin{equation}
\begin{split}
\mathcal{R}(z)
=&\,
\frac{d}{dt_{\rm lb}(z)}
\int_{z_{\max}}^{z}
\psi(z')\,
\frac{dt_{\rm lb}(z')}{dz'} \\
&\qquad \times
\int_{Z_{\min}(z')}^{Z_{\max}(z')}
\eta_{\rm merge}(Z)\,
\mathcal{F}(z',z,Z)\,dZ\,dz',
\end{split}
\label{eq:Merger rate}
\end{equation}
where $t_{\rm lb}(z)$ is the look-back time, $z_{\max}$ is the maximum redshift considered, and $\psi(z')$ is the cosmic star formation rate density. The metallicity integration bounds, $Z_{\min}(z')$ and $Z_{\max}(z')$, delimit the metallicity range considered at each formation redshift. The merger efficiency, $\eta_{\rm merge}(Z)$, is obtained directly from our \textit{COSMIC} simulations and is defined as

\begin{equation}
\eta_{\rm merge}(Z) =
\frac{\mathcal{N}_{\rm merge}(Z)}{M_{\star}(Z)},
\label{eq:Merger efficiency}
\end{equation}
where $\mathcal{N}_{\rm merge}(Z)$ is the number of BNS systems formed at metallicity $Z$ that merge within a Hubble time. The total stellar mass required to produce the simulated population is
$M_{\star}(Z)=M_{\rm single}+M_{\rm binary}$.

The function $\mathcal{F}(z',z,Z)$ describes the contribution of binaries formed at redshift $z'$ and metallicity $Z$ that merge at redshift $z$. It combines the merger-time distribution extracted from our \textit{COSMIC} simulations with the metallicity distribution of star formation:

\begin{equation}
\mathcal{F}(z',z,Z) =
\frac{\mathcal{N}(z,Z)}{\mathcal{N}_{\rm TOT}(Z)}
\,p(z'|Z),
\end{equation}
where $\mathcal{N}(z,Z)$ is the number of BNS systems formed at metallicity $Z$ that merge at redshift $z$, and $\mathcal{N}_{\rm TOT}(Z)$ is the total number of BNS systems formed at that metallicity. The metallicity distribution is modelled as a log-normal distribution with dispersion $\sigma=0.2$ in log-space:

\begin{equation}
p(z'|Z) =
\frac{1}{\sqrt{2\pi}\sigma}
\exp\!\left[
-\frac{
\left(
\log(Z/Z_\odot)-\log(\bar{Z}(z')/Z_\odot)
\right)^2
}{2\sigma^2}
\right],
\end{equation}
where $\bar{Z}(z')$ is the mean metallicity of star formation at redshift $z'$.

For the analysis of the population properties, we also define the formation efficiency and merger fraction as

\begin{equation}
\eta(Z) =
\frac{\mathcal{N}_{\rm TOT}(Z)}{M_{\star}(Z)},
\label{eq:formation efficiency}
\end{equation}

\begin{equation}
\epsilon(Z) =
\frac{\mathcal{N}_{\rm merge}(Z)}
{\mathcal{N}_{\rm TOT}(Z)},
\label{eq:merger fraction}
\end{equation}
where $\mathcal{N}_{\rm TOT}(Z)$ denotes the total number of BNS systems formed at metallicity $Z$. The stellar mass $M_{\star}(Z)$ depends on the adopted initial mass function (IMF) and binary fraction, which is fixed to 50\% in this work.

\subsection{Star formation and metallicity evolution}

We adopt the cosmic star formation rate density from \citet{2017ApJ...840...39M}, given by

\begin{equation}
\psi(z') =
0.01\,
\frac{(1+z')^{2.6}}
{1+\left(\dfrac{1+z'}{3.2}\right)^{6.2}}
\ \mathrm{M_\odot\,yr^{-1}\,Mpc^{-3}}.
\label{eq:SFR-Madau}
\end{equation}

To account for uncertainties in the redshift evolution of the mean metallicity, we consider three prescriptions. The first two are observationally motivated relations implemented in \textit{cosmoRate}. The \textit{linear} prescription combines stellar metallicity measurements from the Sloan Digital Sky Survey and metallicity estimates of damped Ly$\alpha$ absorbers. It is expressed as

\begin{equation}
\log\left(\frac{\bar{Z}(z)}{Z_{\odot}}\right)
= a+bz,
\label{eq:linear-met}
\end{equation}
with $a=\log(1.04)$ \citep{2008MNRAS.383.1439G} and $b=-0.25$ \citep{2018A&A...611A..76D}.

The \textit{MandF2017} prescription is based on observational constraints on the evolution of the gas-phase metallicity of galaxies \citep{2017ApJ...840...39M} and follows

\begin{equation}
\log\left(\frac{\bar{Z}(z)}{Z_{\odot}}\right)
= a-bz^c,
\label{eq:MandF2017-met}
\end{equation}
with $a=0.153$, $b=0.074$, and $c=1.34$.

Finally, we consider the analytical prescription proposed by \citet{2016Natur.534..512B}, that we call \textit{Madau\_pw}, which relates the mean metallicity to the integrated cosmic star formation history:

\begin{equation}
\bar{Z}(z) =
\frac{y(1-R)}{\rho_b}
\int_z^{z_{\max}}
\frac{
10^{0.5}\,\psi(z')
}{
H_0(1+z')
\sqrt{\Omega_m(1+z')^3+\Omega_\Lambda}
}
\,dz'.
\label{eq:analytical-met}
\end{equation}

The parameters of the \textit{linear} and \textit{MandF2017} prescriptions are defined for a solar metallicity of $Z_\odot=0.02$. We therefore consistently rescale these relations to $Z_\odot=0.014$, as adopted throughout this work.

\subsection{Cosmological parameters}

Throughout the calculations, we adopt a flat $\Lambda$CDM cosmology with
$H_0=68\,\mathrm{km\,s^{-1}\,Mpc^{-1}}$,
$\Omega_\Lambda=0.69$, and
$\Omega_m=0.31$, following \citet{2016A&A...594A..13P}.
For the analytical metallicity prescription, we further adopt a stellar mass return fraction $R=0.27$, a net metal yield $y=0.019$, and a present-day baryon density

\begin{equation}
\rho_b =
2.77\times10^{11}\,\Omega_b h_0^2
\ \mathrm{M_\odot\,Mpc^{-3}},
\end{equation}
where $\Omega_b$ is the baryon density parameter and $h_0=H_0/(100\,\mathrm{km\,s^{-1}\,Mpc^{-1}})$ \citep{2016Natur.534..512B}.

The \textit{cosmoRate} source code is publicly available at
\url{https://gitlab.com/Filippo.santoliquido/cosmo_rate_public}.

\section{Formation channels characterization} \label{app:formation channels caracterization}

\begin{figure}[!ht]
    \centering
    \includegraphics[width=0.88\linewidth]{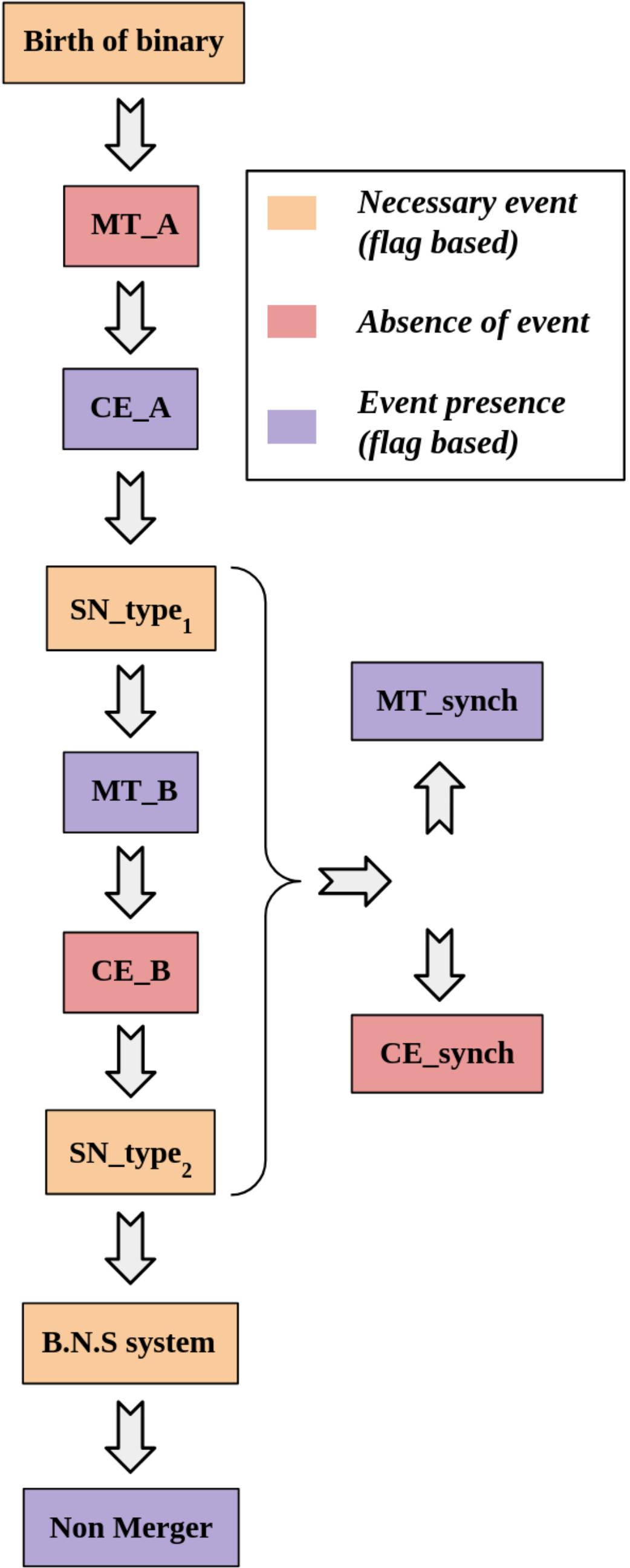}
    \caption{Schematic representation of the formation analysis method described in Section~\ref{analysis method}. The colored boxes illustrate how our framework reconstructs the evolutionary path of a system by identifying the different events, their presence or absence, and, when present, their associated characteristics. The figure shows an example of a possible evolutionary path.}
    \label{fig:method_cartoon}
\end{figure}

The formation channels are defined through logical combinations of the evolutionary flags introduced in Sect.~\ref{analysis method}. The complete classification criteria are summarised in Table~\ref{tab:channel_definitions}. Each column corresponds to a distinct formation channel and its associated evolutionary pathway, while each row specifies the condition imposed on a given evolutionary flag. The classification criteria are provided separately for each \texttt{CE\_KICKFLAG} prescription, as this parameter determines whether pre- or post-CE stellar masses and orbital separations are used when applying natal kicks to supernovae occurring during a CE phase (see Sect.~\ref{parameter spaces}).

\begin{table}[p]
\centering

\begin{minipage}[t][1.0\textheight][s]{0.5\textwidth}
\captionsetup{width=\linewidth}
\caption{Evolutionary-sequence criteria defining the formation channels. Path labels (a, b, c) identify alternative evolutionary sequences within each channel and \texttt{CE\_KICKFLAG} prescription. An asterisk denotes an unconstrained flag.}
\label{tab:channel_definitions}

\footnotesize
\renewcommand{\arraystretch}{1.3}
\setlength{\tabcolsep}{2pt}
\setlength{\arrayrulewidth}{0.3pt}
\setlength{\fboxsep}{4pt}
\setlength{\fboxrule}{0.5pt}

\newcolumntype{C}{>{\centering\arraybackslash}X}
\newcommand{\ccell}[1]{\parbox[c]{\hsize}{\centering #1}}


\noindent\fbox{%
\begin{minipage}{\dimexpr\linewidth-2\fboxsep-2\fboxrule\relax}

\textbf{\large Low progenitor-mass channels}

\vspace{0.2cm}


\begin{tabularx}{\linewidth}{@{}|>{\centering\arraybackslash}p{1.45cm}|C|C|C|@{}}
\hline
\rowcolor{monorange!20}
\multicolumn{4}{|l|}{\textbf{\texttt{CE\_KICKFLAG = 1}}}\\
\hline
\textbf{Flag} & \textbf{L0} & \textbf{L1} & \textbf{L2}\\
\hline

\texttt{MT\_A} &
\ccell{\textit{a,b}: $\{0,5,6,7\}$\\
\textit{c}: $0$} &
\ccell{\textit{a}: $\{5,6,7\}$\\
\textit{b,c}: $0$} &
-- \\[2pt]
\hline

\texttt{CE\_A} &
$0$ & $0$ & -- \\[2pt]
\hline

\texttt{MT\_B} &
$0$ & $0$ & -- \\[2pt]
\hline

\texttt{CE\_B} &
$0$ &
\ccell{\textit{a,b}: $2$\\
\textit{c}: $0$} &
-- \\[2pt]
\hline

\texttt{MT\_synch} &
$0$ &
\ccell{\textit{a}: $\{0,1,2,3\}$\\
\textit{b}: $1$\\
\textit{c}: $\{0,2,3\}$} &
-- \\[2pt]
\hline

\texttt{CE\_synch} &
\ccell{\textit{a}: $0$\\
\textit{b}: $2.1$\\
\textit{c}: $4.2$} &
\ccell{\textit{a,b}: $0$\\
\textit{c}: $1.2$} &
-- \\[2pt]
\hline
\end{tabularx}

\vspace{0.3cm}


\begin{tabularx}{\linewidth}{@{}|>{\centering\arraybackslash}p{1.45cm}|C|C|C|@{}}
\hline
\rowcolor{monbleu!20}
\multicolumn{4}{|l|}{\textbf{\texttt{CE\_KICKFLAG = 2}}}\\
\hline
\textbf{Flag} & \textbf{L0} & \textbf{L1} & \textbf{L2}\\
\hline

\texttt{MT\_A} &
$\{0,5,7\}$ &
\ccell{\textit{a}: $\{0,5,7\}$\\
\textit{b}: $*$} &
$0$ \\[2pt]
\hline

\texttt{CE\_A} &
$0$ & $0$ & $0$ \\[2pt]
\hline

\texttt{MT\_B} &
$0$ & $0$ & $0$ \\[2pt]
\hline

\texttt{CE\_B} &
$0$ &
\ccell{\textit{a}: $0$\\
\textit{b}: $2$} &
$0$ \\[2pt]
\hline

\texttt{MT\_synch} &
$0$ &
\ccell{\textit{a}: $0$\\
\textit{b}: $\{0,1,2,3\}$} &
$0$ \\[2pt]
\hline

\texttt{CE\_synch} &
$0$ &
\ccell{\textit{a}: $2.1$\\
\textit{b}: $0$} &
$4.2$ \\[2pt]
\hline
\end{tabularx}

\end{minipage}%
}

\vspace{\fill}


\noindent\fbox{%
\begin{minipage}{\dimexpr\linewidth-2\fboxsep-2\fboxrule\relax}

\textbf{\large High progenitor-mass channels}

\vspace{0.2cm}


\begin{tabularx}{\linewidth}{@{}|>{\centering\arraybackslash}p{1.45cm}|C|C|C|@{}}
\hline
\rowcolor{monorange!20}
\multicolumn{4}{|l|}{\textbf{\texttt{CE\_KICKFLAG = 1}}}\\
\hline
\textbf{Flag} & \textbf{H1} & \textbf{H2} & \textbf{H3}\\
\hline

\texttt{MT\_A} &
\ccell{\textit{a,c}: $0$\\
\textit{b}: $\{0,5,6,7\}$} &
$\{0,1,2,3,4\}$ &
$0$ \\[2pt]
\hline

\texttt{CE\_A} &
$0$ &
$\{3,4\}$ &
$\{1,2\}$ \\[2pt]
\hline

\texttt{MT\_B} &
\ccell{\textit{a,c}: $0$\\
\textit{b}: $*$} &
$0$ &
$0$ \\[2pt]
\hline

\texttt{CE\_B} &
\ccell{\textit{a,b}: $2$\\
\textit{c}: $0$} &
$0$ &
$2$ \\[2pt]
\hline

\texttt{MT\_synch} &
\ccell{\textit{a,c}: $\{0,2,3\}$\\
\textit{b}: $\{0,1,2,3\}$} &
$\{0,1,2,3\}$ &
$\{0,2,3\}$ \\[2pt]
\hline

\texttt{CE\_synch} &
\ccell{\textit{a}: $1.1$\\
\textit{b}: $0$\\
\textit{c}: $1.2$} &
$0$ &
$*$ \\[2pt]
\hline
\end{tabularx}

\vspace{0.3cm}


\begin{tabularx}{\linewidth}{@{}|>{\centering\arraybackslash}p{1.45cm}|C|C|C|@{}}
\hline
\rowcolor{monbleu!20}
\multicolumn{4}{|l|}{\textbf{\texttt{CE\_KICKFLAG = 2}}}\\
\hline
\textbf{Flag} & \textbf{H1} & \textbf{H2} & \textbf{H3}\\
\hline

\texttt{MT\_A} &
$\{0,5,6,7\}$ &
\ccell{\textit{a}: $0$\\
\textit{b}: $\{0,1,2,3,4\}$} &
$0$ \\[2pt]
\hline

\texttt{CE\_A} &
$0$ &
\ccell{\textit{a}: $0$\\
\textit{b}: $\{3,4\}$} &
\ccell{\textit{a}: $\{1,2\}$\\
\textit{b}: $0$} \\[2pt]
\hline

\texttt{MT\_B} &
$*$ & $0$ & $0$ \\[2pt]
\hline

\texttt{CE\_B} &
$2$ & $0$ & $2$ \\[2pt]
\hline

\texttt{MT\_synch} &
$\{0,1,2,3\}$ &
\ccell{\textit{a}: $\{0,2,3\}$\\
\textit{b}: $\{0,1,2,3\}$} &
$\{0,2,3\}$ \\[2pt]
\hline

\texttt{CE\_synch} &
\ccell{\textit{a}: $1.1$\\
\textit{b}: $0$} &
\ccell{\textit{a}: $1.2$\\
\textit{b}: $0$} &
\ccell{\textit{a}: $*$\\
\textit{b}: $1.1$} \\[2pt]
\hline
\end{tabularx}

\end{minipage}%
}

\vspace{\fill}

\footnotesize
\raggedright

\end{minipage}
\end{table}

\normalsize

\FloatBarrier

\FloatBarrier

\section{Parameter spaces}
\label{app:Parameter_spaces}
\onecolumn

\begin{figure*}
    \centering
    \includegraphics[width=0.95\textwidth]{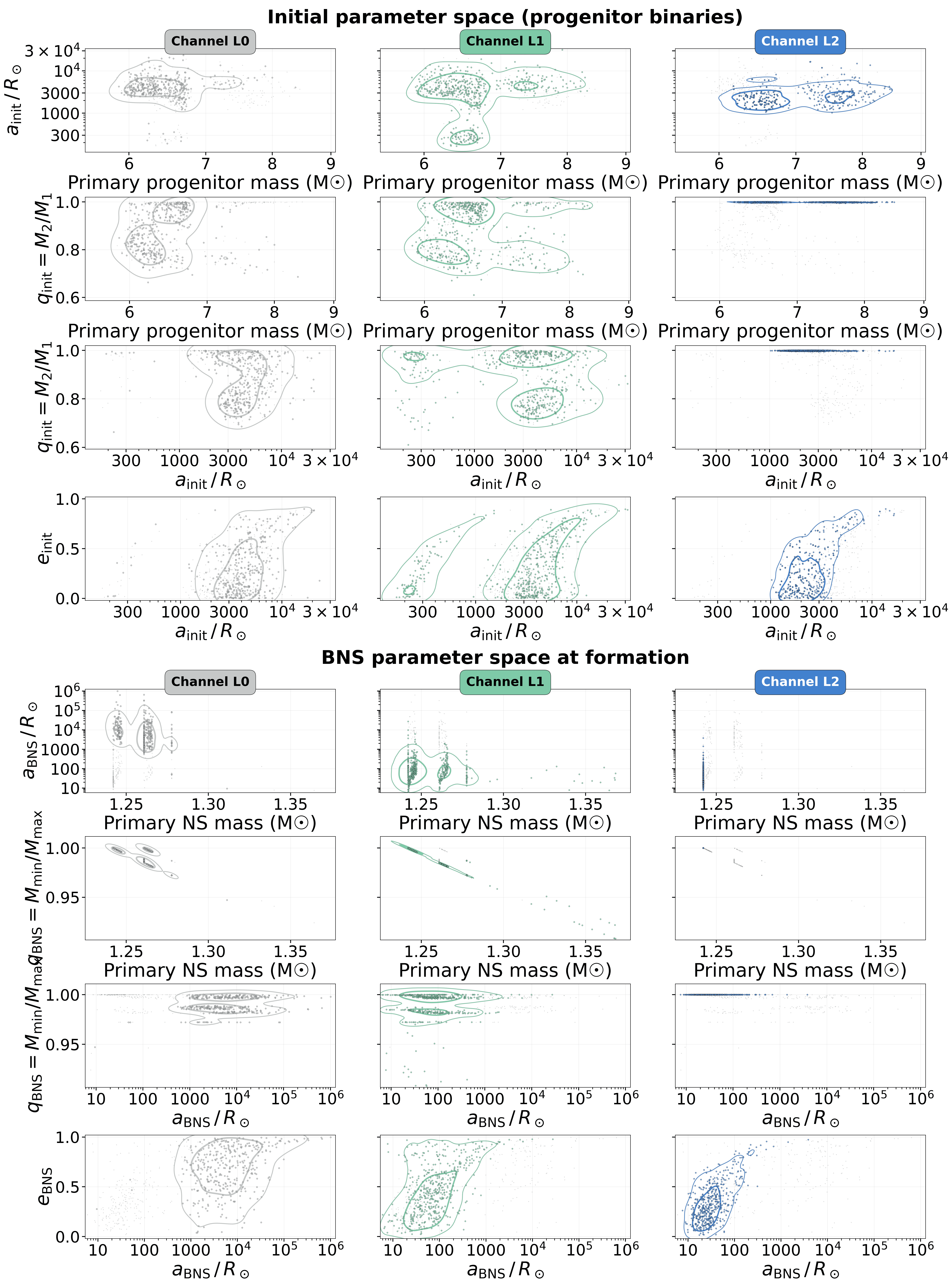}
    \caption{Same as Fig.~\ref{fig:parameter_spaces_merged}, but showing only the low-mass formation channels for better visibility.}
    \label{fig:parameter_spaces_low}
\end{figure*}

\begin{figure*}
    \centering
    \includegraphics[width=0.95\textwidth]{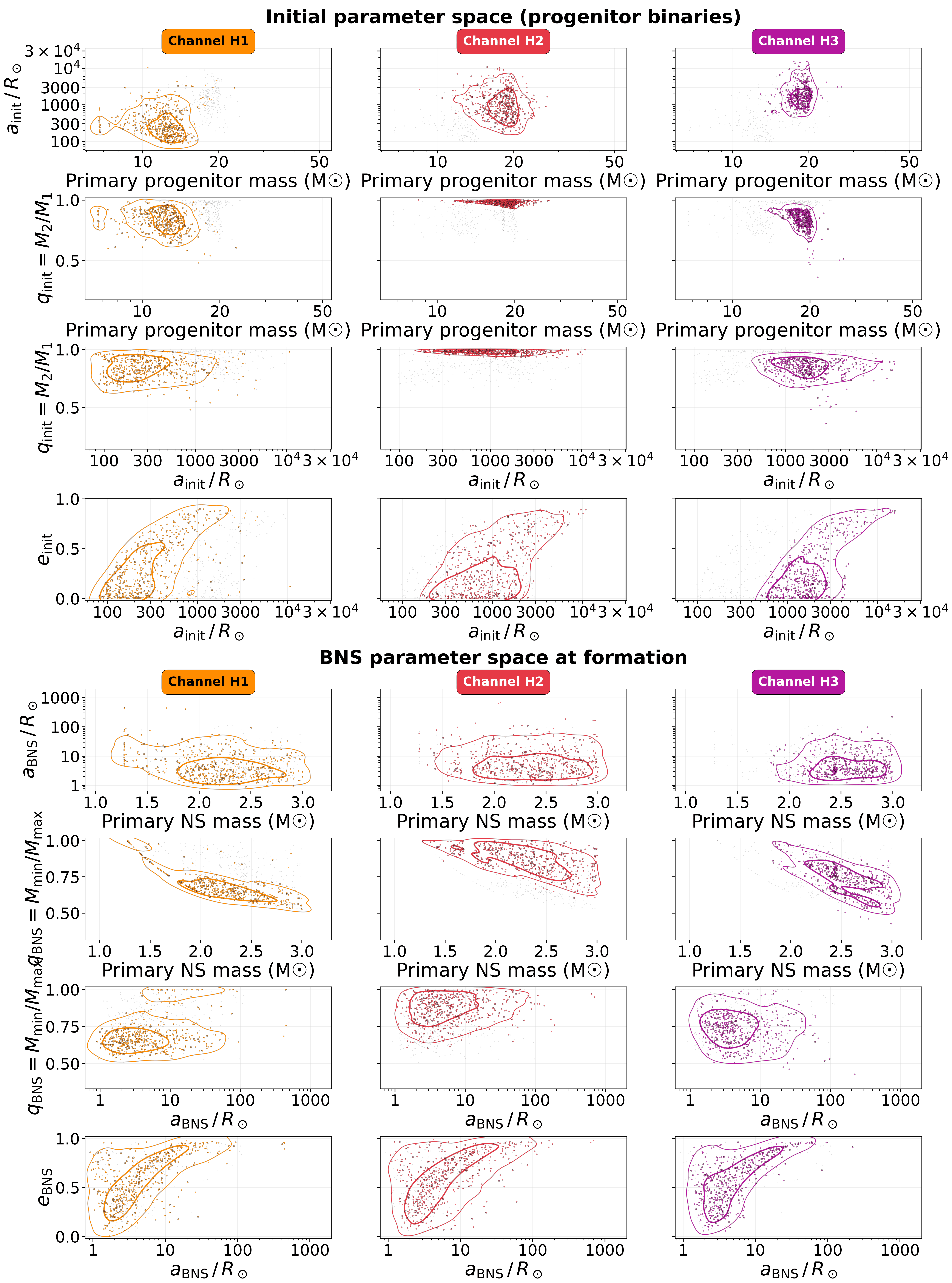}
    \caption{Same as Fig.~\ref{fig:parameter_spaces_merged}, but showing only the high-mass formation channels for better visibility.}
    \label{fig:parameter_spaces_high}
\end{figure*}

\FloatBarrier
\section{Formation efficiency tables}
\label{app:formation_efficiency}

We now examine how the relative contributions of the different formation channels vary with metallicity. To this end, we compute the percentage of models in which each channel is dominant, as shown in Table~\ref{tab:dominant_channels_Z}. This table gives the general trends with metallicity over our entire sample of $72$ models. For each model and at each of the four metallicity bins, we identify the channel that dominates the considered BNS population in terms of $\eta$ and of $\eta_{\rm merge}$. Each cell gives the percentage of models in which a given channel dominates, i.e. the number of models where the channel dominates divided by the total number of models. While these percentages assume that every combination of binary parameters is equally plausible, which has no physical basis without comparison to direct BNS observables, our aim is to highlight the metallicity-dependent features that can be common to most binary-parameters combinations.  As a complementary approach, Table~\ref{tab:mean_channels_Z} gives, for each channel, the mean fraction of the total contribution within each model, averaged over all models.

\begin{table*}[!ht]
\centering
\resizebox{\textwidth}{!}{%
\begin{tabular}{llcccccc}
\toprule
 & & \multicolumn{3}{c}{Low-mass channels} & \multicolumn{3}{c}{High-mass channels} \\
\cmidrule(lr){3-5} \cmidrule(lr){6-8}
$Z$ & & 0 & 1 & 2 & 1 & 2 & 3 \\
\midrule
\multirow{2}{*}{$1\times10^{-4}$} & $\eta_{\rm form}$ & \makebox[1.15cm][c]{2.7\%} & \makebox[1.15cm][c]{\textbf{60.3\%}} & \makebox[1.15cm][c]{0\%} & \makebox[1.15cm][c]{24.7\%} & \makebox[1.15cm][c]{12.3\%} & \makebox[1.15cm][c]{0\%} \\
 & $\eta_{\rm merge}$ & \makebox[1.15cm][c]{0\%} & \makebox[1.15cm][c]{26\%} & \makebox[1.15cm][c]{0\%} & \makebox[1.15cm][c]{\textbf{38.4\%}} & \makebox[1.15cm][c]{35.6\%} & \makebox[1.15cm][c]{0\%} \\
\midrule
\multirow{2}{*}{$1.9\times10^{-4}$} & $\eta_{\rm form}$ & \cellcolor{monbleu!50}\makebox[0pt][l]{\hspace{-0.45em}\raisebox{0.65ex}{$\scriptstyle \pmb{\boldsymbol{\uparrow}}$}}\makebox[1.15cm][c]{25\%} & \cellcolor{monorange!50}\makebox[0pt][l]{\hspace{-0.45em}\raisebox{0.65ex}{$\scriptstyle \pmb{\boldsymbol{\downarrow}}$}}\makebox[1.15cm][c]{15.3\%} & \makebox[1.15cm][c]{0\%} & \cellcolor{monbleu!50}\makebox[0pt][l]{\hspace{-0.45em}\raisebox{0.65ex}{$\scriptstyle \pmb{\boldsymbol{\uparrow}}$}}\makebox[1.15cm][c]{\textbf{41.7\%}} & \makebox[1.15cm][c]{18.1\%} & \makebox[1.15cm][c]{0\%} \\
 & $\eta_{\rm merge}$ & \makebox[1.15cm][c]{0\%} & \cellcolor{monorange!50}\makebox[0pt][l]{\hspace{-0.45em}\raisebox{0.65ex}{$\scriptstyle \pmb{\boldsymbol{\downarrow}}$}}\makebox[1.15cm][c]{2.8\%} & \makebox[1.15cm][c]{2.8\%} & \makebox[1.15cm][c]{44.4\%} & \makebox[1.15cm][c]{\textbf{50\%}} & \makebox[1.15cm][c]{0\%} \\
\midrule
\multirow{2}{*}{$1\times10^{-3}$} & $\eta_{\rm form}$ & \makebox[1.15cm][c]{12.3\%} & \makebox[1.15cm][c]{20.5\%} & \makebox[1.15cm][c]{0\%} & \cellcolor{monorange!50}\makebox[0pt][l]{\hspace{-0.45em}\raisebox{0.65ex}{$\scriptstyle \pmb{\boldsymbol{\downarrow}}$}}\makebox[1.15cm][c]{17.8\%} & \cellcolor{monbleu!50}\makebox[0pt][l]{\hspace{-0.45em}\raisebox{0.65ex}{$\scriptstyle \pmb{\boldsymbol{\uparrow}}$}}\makebox[1.15cm][c]{\textbf{49.3\%}} & \makebox[1.15cm][c]{0\%} \\
 & $\eta_{\rm merge}$ & \makebox[1.15cm][c]{0\%} & \makebox[1.15cm][c]{0\%} & \makebox[1.15cm][c]{1.4\%} & \makebox[1.15cm][c]{32.9\%} & \cellcolor{monbleu!50}\makebox[0pt][l]{\hspace{-0.45em}\raisebox{0.65ex}{$\scriptstyle \pmb{\boldsymbol{\uparrow}}$}}\makebox[1.15cm][c]{\textbf{65.8\%}} & \makebox[1.15cm][c]{0\%} \\
\midrule
\multirow{2}{*}{$1.4\times10^{-2}$} & $\eta_{\rm form}$ & \makebox[1.15cm][c]{11\%} & \makebox[1.15cm][c]{31.5\%} & \makebox[1.15cm][c]{0\%} & \cellcolor{monbleu!50}\makebox[0pt][l]{\hspace{-0.45em}\raisebox{0.65ex}{$\scriptstyle \pmb{\boldsymbol{\uparrow}}$}}\makebox[1.15cm][c]{\textbf{49.3\%}} & \cellcolor{monorange!50}\makebox[0pt][l]{\hspace{-0.45em}\raisebox{0.65ex}{$\scriptstyle \pmb{\boldsymbol{\downarrow}}$}}\makebox[1.15cm][c]{8.2\%} & \makebox[1.15cm][c]{0\%} \\
 & $\eta_{\rm merge}$ & \makebox[1.15cm][c]{0\%} & \makebox[1.15cm][c]{8.2\%} & \makebox[1.15cm][c]{1.4\%} & \cellcolor{monbleu!50}\makebox[0pt][l]{\hspace{-0.45em}\raisebox{0.65ex}{$\scriptstyle \pmb{\boldsymbol{\uparrow}}$}}\makebox[1.15cm][c]{\textbf{49.3\%}} & \cellcolor{monorange!50}\makebox[0pt][l]{\hspace{-0.45em}\raisebox{0.65ex}{$\scriptstyle \pmb{\boldsymbol{\downarrow}}$}}\makebox[1.15cm][c]{41.1\%} & \makebox[1.15cm][c]{0\%} \\
\bottomrule
\end{tabular}}
\caption{Percentage of models (at fixed $Z$, all parameter combinations) whose dominant channel is the one in the column, in terms of formation efficiency ($\eta_{\rm form}$) and merger efficiency ($\eta_{\rm merge}$, BNS merging within a Hubble time per unit of stellar mass formed). Number of models per metallicity: 72. Cells highlighted in blue ($\uparrow$, increase) or orange ($\downarrow$, decrease) differ by at least 15 percentage points from the same cell in the previous row.}
\label{tab:dominant_channels_Z}
\end{table*}

\begin{table*}
\centering
\resizebox{\textwidth}{!}{%
\begin{tabular}{llcccccc}
\toprule
 & & \multicolumn{3}{c}{Low-mass channels} & \multicolumn{3}{c}{High-mass channels} \\
\cmidrule(lr){3-5} \cmidrule(lr){6-8}
$Z$ & & 0 & 1 & 2 & 1 & 2 & 3 \\
\midrule
\multirow{2}{*}{$1\times10^{-4}$} & $\eta_{\rm form}$ & \makebox[1.15cm][c]{10\%} & \makebox[1.15cm][c]{\textbf{43\%}} & \makebox[1.15cm][c]{1.2\%} & \makebox[1.15cm][c]{18.6\%} & \makebox[1.15cm][c]{18.1\%} & \makebox[1.15cm][c]{4.8\%} \\
 & $\eta_{\rm merge}$ & \makebox[1.15cm][c]{$<$0.1\%} & \makebox[1.15cm][c]{21.1\%} & \makebox[1.15cm][c]{0.3\%} & \makebox[1.15cm][c]{28.1\%} & \makebox[1.15cm][c]{\textbf{37.4\%}} & \makebox[1.15cm][c]{9.6\%} \\
\midrule
\multirow{2}{*}{$1.9\times10^{-4}$} & $\eta_{\rm form}$ & \makebox[1.15cm][c]{17.6\%} & \cellcolor{monorange!50}\makebox[0pt][l]{\hspace{-0.45em}\raisebox{0.65ex}{$\scriptstyle \pmb{\boldsymbol{\downarrow}}$}}\makebox[1.15cm][c]{20.2\%} & \makebox[1.15cm][c]{1.7\%} & \makebox[1.15cm][c]{\textbf{27.1\%}} & \makebox[1.15cm][c]{23.7\%} & \makebox[1.15cm][c]{3.9\%} \\
 & $\eta_{\rm merge}$ & \makebox[1.15cm][c]{0\%} & \cellcolor{monorange!50}\makebox[0pt][l]{\hspace{-0.45em}\raisebox{0.65ex}{$\scriptstyle \pmb{\boldsymbol{\downarrow}}$}}\makebox[1.15cm][c]{2.3\%} & \makebox[1.15cm][c]{2.5\%} & \makebox[1.15cm][c]{37.4\%} & \makebox[1.15cm][c]{\textbf{50.4\%}} & \makebox[1.15cm][c]{6.7\%} \\
\midrule
\multirow{2}{*}{$1\times10^{-3}$} & $\eta_{\rm form}$ & \makebox[1.15cm][c]{13\%} & \makebox[1.15cm][c]{20.6\%} & \makebox[1.15cm][c]{2.2\%} & \makebox[1.15cm][c]{16.7\%} & \cellcolor{monbleu!50}\makebox[0pt][l]{\hspace{-0.45em}\raisebox{0.65ex}{$\scriptstyle \pmb{\boldsymbol{\uparrow}}$}}\makebox[1.15cm][c]{\textbf{40.6\%}} & \makebox[1.15cm][c]{5.3\%} \\
 & $\eta_{\rm merge}$ & \makebox[1.15cm][c]{$<$0.1\%} & \makebox[1.15cm][c]{2.1\%} & \makebox[1.15cm][c]{1.9\%} & \makebox[1.15cm][c]{28.1\%} & \makebox[1.15cm][c]{\textbf{61.4\%}} & \makebox[1.15cm][c]{6.3\%} \\
\midrule
\multirow{2}{*}{$1.4\times10^{-2}$} & $\eta_{\rm form}$ & \makebox[1.15cm][c]{10.7\%} & \makebox[1.15cm][c]{\textbf{33.2\%}} & \makebox[1.15cm][c]{5.9\%} & \makebox[1.15cm][c]{23.3\%} & \cellcolor{monorange!50}\makebox[0pt][l]{\hspace{-0.45em}\raisebox{0.65ex}{$\scriptstyle \pmb{\boldsymbol{\downarrow}}$}}\makebox[1.15cm][c]{18.9\%} & \makebox[1.15cm][c]{1\%} \\
 & $\eta_{\rm merge}$ & \makebox[1.15cm][c]{$<$0.1\%} & \makebox[1.15cm][c]{8\%} & \makebox[1.15cm][c]{2.2\%} & \makebox[1.15cm][c]{\textbf{42.6\%}} & \cellcolor{monorange!50}\makebox[0pt][l]{\hspace{-0.45em}\raisebox{0.65ex}{$\scriptstyle \pmb{\boldsymbol{\downarrow}}$}}\makebox[1.15cm][c]{42.1\%} & \makebox[1.15cm][c]{1.9\%} \\
\bottomrule
\end{tabular}}
\caption{Mean over models (at fixed $Z$, all parameter combinations) of the fraction of each channel, relative to all BNS (formation) or all BNS merging within a Hubble time (merger), including systems not assigned to any channel. Models used per metallicity: 72. Cells highlighted in blue ($\uparrow$, increase) or orange ($\downarrow$, decrease) differ by at least 15 percentage points from the same cell in the previous row.}
\label{tab:mean_channels_Z}
\end{table*}

\FloatBarrier

\section{Metallicity-redshift relations impacts on the merger rate}
\label{app:met-z-relation}

\begin{figure}[!ht]
    \centering
    \includegraphics[width=1.0\linewidth]{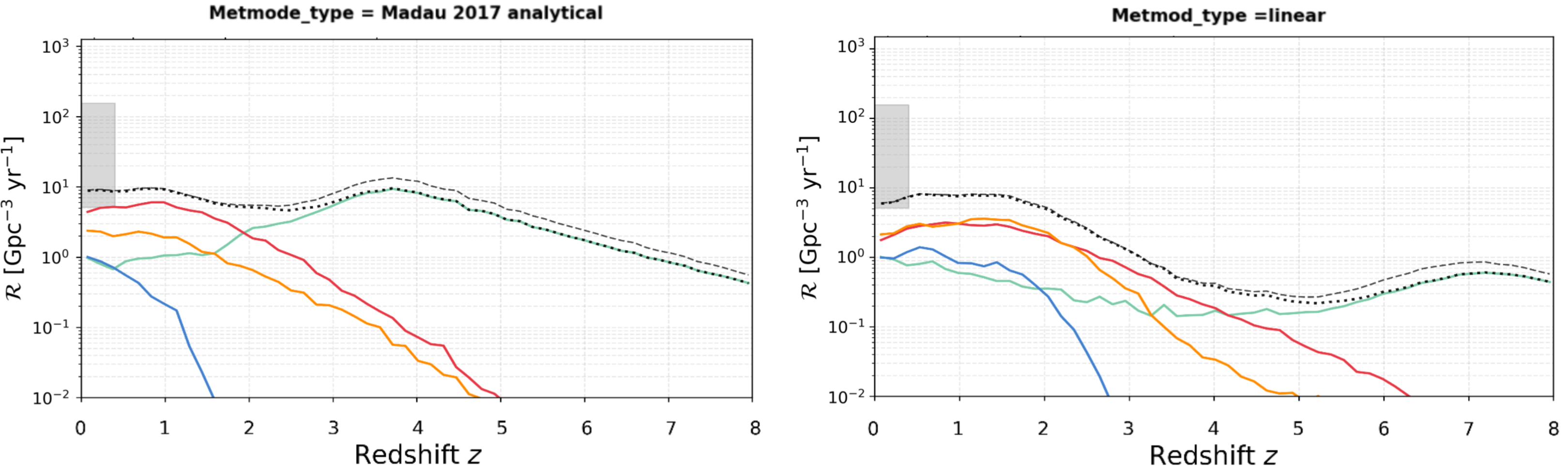}
    \caption{Cosmological BNS merger rate as a function of redshit. This figure shows two identical models with \texttt{ALPHA = 0.5}, \texttt{KICKFLAG = 2}, \texttt{QCFLAG = 5} and \texttt{CE\_KICKLFAG = 2} that differ only in the metallicity-redshift relation:  \texttt{Madau\_pw} (left) and  \texttt{Linear} (right). For \texttt{Linear}, H1 and H2 contribute almost equally to the local merger rate. For \texttt{Madau\_pw}, H2 contributes more than $50\,\%$ more than H1 at local redshift. In this model, H2 dominates at lower metallicity and H1 at higher metallicity since \texttt{Madau\_pw} forms the systems at lower metallicities than \texttt{Linear}.}
    \label{fig:merger rate metallicity redshift relation}
\end{figure}

\begin{table*}[!ht]
\centering
\resizebox{\textwidth}{!}{%
\small
\begin{tabular}{lcccccc}
\toprule
 & \multicolumn{3}{c}{Low-mass channels} & \multicolumn{3}{c}{High-mass channels} \\
\cmidrule(lr){2-4} \cmidrule(lr){5-7}
$Z$-evolution & 0 & 1 & 2 & 1 & 2 & 3 \\
\midrule
\shortstack[l]{Linear\\[-1pt]{\scriptsize ($N=72$)}} & \makebox[1.15cm][c]{0\%} & \makebox[1.15cm][c]{0\%} & \makebox[1.15cm][c]{4.2\%} & \makebox[1.15cm][c]{41.7\%} & \cellcolor{monorange!30}\makebox[1.15cm][c]{\textbf{54.2\%}} & \makebox[1.15cm][c]{0\%} \\
\midrule
\shortstack[l]{MandF2017\\[-1pt]{\scriptsize ($N=72$)}} & \makebox[1.15cm][c]{0\%} & \makebox[1.15cm][c]{2.8\%} & \makebox[1.15cm][c]{5.6\%} & \cellcolor{monorange!30}\makebox[1.15cm][c]{\textbf{51.4\%}} & \makebox[1.15cm][c]{40.3\%} & \makebox[1.15cm][c]{0\%} \\
\midrule
\shortstack[l]{Madau\_pw\\[-1pt]{\scriptsize ($N=72$)}} & \makebox[1.15cm][c]{0\%} & \makebox[1.15cm][c]{0\%} & \makebox[1.15cm][c]{2.8\%} & \makebox[1.15cm][c]{23.6\%} & \cellcolor{monorange!30}\makebox[1.15cm][c]{\textbf{73.6\%}} & \makebox[1.15cm][c]{0\%} \\
\bottomrule
\end{tabular}}
\caption{Percentage of models whose dominant channel (highest local merger rate) is the one in the column, for each $Z$-evolution relation, including all models for which the local merger rate could be computed, without applying the LVK compatibility criterion. Number of models: Linear: 72, MandF2017: 72, Madau\_pw: 72. The maximum of each row is shown in bold, with a blue background.}
\label{tab:dominant_channels_all_models_zevol}
\end{table*}

\begin{table*}[!ht]
\centering
\resizebox{\textwidth}{!}{%
\small
\begin{tabular}{lcccccc}
\toprule
 & \multicolumn{3}{c}{Low-mass channels} & \multicolumn{3}{c}{High-mass channels} \\
\cmidrule(lr){2-4} \cmidrule(lr){5-7}
$Z$-evolution & 0 & 1 & 2 & 1 & 2 & 3 \\
\midrule
\shortstack[l]{Linear\\[-1pt]{\scriptsize ($N=27$)}} & \makebox[1.15cm][c]{$<$0.1\%} & \makebox[1.15cm][c]{1.4\%} & \makebox[1.15cm][c]{1.4\%} & \cellcolor{monorange!30}\makebox[1.15cm][c]{\textbf{54.6\%}} & \makebox[1.15cm][c]{32\%} & \makebox[1.15cm][c]{10.7\%} \\
\midrule
\shortstack[l]{Madau\_pw\\[-1pt]{\scriptsize ($N=42$)}} & \makebox[1.15cm][c]{$<$0.1\%} & \makebox[1.15cm][c]{1.5\%} & \makebox[1.15cm][c]{0.6\%} & \makebox[1.15cm][c]{34.2\%} & \cellcolor{monorange!30}\makebox[1.15cm][c]{\textbf{56.5\%}} & \makebox[1.15cm][c]{7.2\%} \\
\bottomrule
\end{tabular}}
\caption{Mean over LVK-compatible models of the local merger-rate fraction of each channel, relative to the total local merger rate, including systems not shown as a column, for each $Z$-evolution relation, restricted to models whose total merger rate at the redshift closest to $z=0$ lies within the LVK uncertainty band (5.1--154.7~Gpc$^{-3}$~yr$^{-1}$). Models used: Linear: 27, Madau\_pw: 42. The maximum of each row is shown in bold, with a blue background.}
\label{tab:mean_channels_lvk_zevol}
\end{table*}

\FloatBarrier
\end{document}